\RequirePackage{fix-cm}
\documentclass[letterpaper,twoside]{informs4}
\RequirePackage{tgtermes}
\RequirePackage{newtxtext}
\RequirePackage{newtxmath}
\RequirePackage{bm}
\RequirePackage{endnotes}

\OneAndAHalfSpacedXII 

\usepackage[ruled,vlined,linesnumbered]{algorithm2e}
\usepackage{tikz}

\usepackage{array}
\usepackage{tabularx}

\usepackage{hyperref}
\hypersetup{hidelinks}

\usepackage{natbib}
 \bibpunct[, ]{(}{)}{,}{a}{}{,}%
 \def\bibfont{\small}
 \def\BIBand{and}%

\usepackage{amsmath,amsfonts,bm}

\newcommand*{\dif}{\mathop{}\!\mathrm{d}}

\newcommand{\interior}[1]{%
  {\kern0pt#1}^{\mathrm{o}}%
}

\ifx\QED\undefined
\def\QED{~\rule[-1pt]{5pt}{5pt}\par\medskip}
\fi

\def\1{\bm{1}}

\def\vzero{{\bm{0}}}

\def\veta{{\bm{\eta}}}

\def\vpi{{\bm{\pi}}}

\def\vd{{\bm{d}}}

\def\vg{{\bm{g}}}
\def\vh{{\bm{h}}}

\def\vl{{\bm{l}}}

\def\vq{{\bm{q}}}

\def\vs{{\bm{s}}}

\def\vu{{\bm{u}}}
\def\vv{{\bm{v}}}
\def\vw{{\bm{w}}}

\def\vy{{\bm{y}}}
\def\vz{{\bm{z}}}

\def\evb{{b}}
\def\evc{{c}}

\def\eve{{e}}
\def\evf{{f}}

\def\evh{{h}}

\def\evp{{p}}

\def\evt{{t}}

\def\evv{{v}}

\def\evy{{y}}

\def\mLambda{{\bm{\Lambda}}}

\def\mLambda{{\bm{\Lambda}}}
\def\mDelta{{\bm{\Delta}}}

\DeclareMathAlphabet{\mathsfit}{\encodingdefault}{\sfdefault}{m}{sl}
\SetMathAlphabet{\mathsfit}{bold}{\encodingdefault}{\sfdefault}{bx}{n}

\def\gA{{\mathcal{A}}}
\def\gB{{\mathcal{B}}}
\def\gC{{\mathcal{C}}}

\def\gE{{\mathcal{E}}}

\def\gG{{\mathcal{G}}}

\def\gN{{\mathcal{N}}}

\def\gQ{{\mathcal{Q}}}
\def\gR{{\mathcal{R}}}

\def\gW{{\mathcal{W}}}

\def\gY{{\mathcal{Y}}}
\def\gZ{{\mathcal{Z}}}

\def\emC{{C}}

\def\emF{{F}}
\def\emG{{G}}

\EquationsNumberedThrough    

\TheoremsNumberedThrough     
\ECRepeatTheorems

\usepackage{etoolbox}
\usepackage{refcount}
\usepackage{placeins}

\usepackage{microtype}
\hypersetup{pdftitle={A Value Function Perturbation Approach to Continuous Network Design},
 pdfauthor={Junfang Tian, Shihong Sun, and Lei Guo},
 pdfsubject={Preprint with online supplement},
 pdfkeywords={Continuous network design, bilevel optimization, value function perturbation, gradient consistency}}
\makeatletter
\newcommand{\runningtitle}{{\fontsize{8.6}{10}\selectfont
\textbf{Tian, Sun, and Guo:}\enspace\textit{Value Function Perturbation for Continuous Network Design}}}
\def\setoddRH{\vbox{\hbox to\textwidth{\runningtitle\hfil\small\thepage}\vskip5pt\hrule height .5pt}}
\def\setevenRH{\vbox{\hbox to\textwidth{\small\thepage\hfil\runningtitle}\vskip5pt\hrule height .5pt}}
\def\ps@cover{\def\@oddhead{}\let\@evenhead\@oddhead
 \def\@oddfoot{\hfil\small\thepage\hfil}\let\@evenfoot\@oddfoot}
\def\ps@supplement{\def\@oddhead{}\let\@evenhead\@oddhead
 \def\@oddfoot{\hfil\normalsize\thepage\hfil}\let\@evenfoot\@oddfoot}
\makeatother
\newcommand{\VFPASuppSkips}{%
  \setlength{\abovedisplayskip}{4pt plus 2pt minus 1.5pt}%
  \setlength{\belowdisplayskip}{\abovedisplayskip}%
  \setlength{\abovedisplayshortskip}{0pt plus 1.5pt}%
  \setlength{\belowdisplayshortskip}{3pt plus 1.5pt minus 1pt}}
\begin{document}
\microtypesetup{activate=false}
\thispagestyle{cover}
\setlength{\footskip}{26.6pt}
\begingroup
\centering
\vspace*{-27.7pt}
{\fontsize{23.5}{28}\selectfont\bfseries A Value Function Perturbation Approach\\
to Continuous Network Design\par}
\vskip 19.8pt
{\fontsize{14}{17}\selectfont Junfang Tian\textsuperscript{a}\quad
Shihong Sun\textsuperscript{a}\quad Lei Guo\textsuperscript{b,*}\par}
\vskip 11.1pt
{\fontsize{10.6}{13.6}\selectfont
\textsuperscript{a}\,Institute of Systems Engineering, College of Management and Economics, and\\
Laboratory of Computation and Analytics of Complex Management Systems (CACMS),\\
Tianjin University, Tianjin 300072, China\par
\vskip 3pt
\textsuperscript{b}\,School of Business, East China University of Science and Technology,\\
Shanghai 200237, China\par}
\vskip 5.8pt
{\fontsize{9.5}{12}\selectfont\textsuperscript{*}\,Corresponding author.\par}
\vskip 22pt\hrule height .5pt\vskip 16.8pt
{\fontsize{13}{16}\selectfont\bfseries Abstract\par}
\endgroup
\vskip 8pt
{\fontsize{12}{18.1}\selectfont\hyphenpenalty=10000\noindent
The continuous network design problem (CNDP) seeks road capacity expansions that minimize total travel time at user equilibrium plus weighted investment costs. For gradient-based methods, a key challenge in computing the objective gradient is to quantify the indirect effect of capacity expansions through changes in equilibrium link flows. To address this challenge, we develop a value function perturbation approach in which the lower-level traffic assignment objective is perturbed by adding a small multiple of the planner's objective. The right derivative of the perturbed lower-level value function at zero perturbation equals the CNDP objective. The corresponding forward difference quotient yields a continuously differentiable approximation of this objective, even where the equilibrium link-flow mapping is nondifferentiable. We evaluate the gradient of this approximation using the solutions of the original and perturbed traffic assignment problems. Our approach requires neither explicit computation of equilibrium link-flow sensitivities nor differentiation through traffic assignment iterations. Based on the smooth approximation, we develop a value function perturbation algorithm (VFPA) for the CNDP. VFPA applies a nonmonotone spectral projected gradient method to each smooth approximation problem while driving both the perturbation parameter and the projected-gradient tolerance
to zero. We prove that the approximate objective functions converge uniformly and monotonically from below to the CNDP objective.
Under local regularity and smoothness conditions, we establish gradient consistency and show that every accumulation point is first-order stationary for the CNDP.
Numerical experiments on benchmark networks demonstrate the effectiveness of VFPA and its flexibility in accommodating different traffic assignment solvers.\par}
\vskip 17pt
{\fontsize{10.5}{13}\selectfont\noindent\textbf{Keywords}\enspace
Continuous network design, bilevel optimization, value function perturbation, gradient consistency\par}
\clearpage
\setlength{\footskip}{0pt}

\section{Introduction} \label{sec:Intro}

Expanding a congested road can shorten travel times on that road while drawing more traffic onto connecting roads. The benefit of the investment therefore depends on how traffic redistributes across the network. The continuous network design problem (CNDP) asks how much capacity to add to each candidate link to minimize total travel time plus the weighted cost of expansion \citep{Abdulaal1979,Suwansirikul1987}. This naturally leads to a bilevel program \citep{Marcotte1986}. At the upper level, the planner chooses capacity expansions in anticipation of travelers' route choices. At the lower level, these choices satisfy the Wardrop user equilibrium (UE) principle \citep{Wardrop1952}. We refer to the planner's objective evaluated at equilibrium as the overall objective.

The overall objective is generally nonconvex, and the CNDP is strongly NP-hard \citep{Gairing2017}. Existing methods differ in how they represent UE link flows. Some methods treat traffic flows as decision variables alongside capacity expansions and impose the UE conditions as explicit constraints \citep{Marcotte1983,meng_equivalent_2001,
WANG2010482,guo_penalized_2025}. Other methods express UE link flows as a function of capacity expansions. They use this UE link-flow mapping to minimize the overall objective over capacity expansions alone. This paper follows the latter approach.

Existing traffic assignment algorithms enable efficient evaluation of the overall objective even on large networks
\citep{DiLorenzo2015,XieNieLiu2018}. Direct search methods compare overall objective values at different trial designs \citep{Abdulaal1979}. Such comparisons can be computationally expensive, however, because each new design requires a separate UE assignment.
Gradient-based methods can improve search efficiency by adjusting capacity expansions on multiple links simultaneously.

Computing the gradient of the overall objective is generally more demanding than evaluating the objective itself.
The gradient captures both the direct and indirect effects of capacity expansion. The direct effect can be readily computed from the travel time and expansion cost functions with link flows held fixed. The difficulty lies in quantifying the indirect effect, which depends on how UE link flows respond to capacity expansions. Sensitivity-based methods differentiate the UE conditions to compute the derivatives of these flows with respect to capacity expansions (UE link-flow sensitivities) \citep{friesz_sensitivity_1990}. Uniqueness of the UE link-flow vector, however, does not guarantee differentiability of the mapping \citep{patriksson_sensitivity_2004,josefsson_sensitivity_2007}. When these derivatives exist, their computation can be complicated by the nonuniqueness of equilibrium path flows. A common approach to addressing this nonuniqueness is to restrict the sensitivity analysis to a set of linearly independent equilibrium paths \citep{tobin_sensitivity_1988,yangbell2007,chung_sensitivity_2014}.
Identifying such a set and solving the resulting linear system can be computationally expensive, particularly on large networks.

An alternative way to capture the indirect effect of capacity expansion is to differentiate through traffic assignment iterations.
This approach avoids identifying linearly independent equilibrium paths and solving the associated linear system.
Recent studies have used iterative backpropagation \citep{patwary_iterative_2023} and reverse-mode automatic differentiation \citep{LiEtAl2026} to differentiate through these iterations.
The latter can require substantial memory to store intermediate results for backpropagation.
\citet{yu_scalable_2026} reduced memory requirements by exploiting the repeated structure of fixed-point iterations initialized at equilibrium.
However, all three methods still require derivatives of their respective update rules.

This raises a natural question.
Can we use existing traffic assignment solvers to approximate the gradient of the overall objective without differentiating either the UE link-flow mapping or the traffic assignment iterations?

We address this question by perturbing the lower-level objective and examining how its optimal value changes. Our key observation is that adding $\varepsilon$ times the planner's objective to the lower-level objective yields a perturbed value function whose right derivative at $\varepsilon=0$ equals the overall objective.
For each fixed $\varepsilon>0$, the corresponding forward difference quotient defines a smooth approximation of the overall objective. Its gradient can be evaluated by solving two convex traffic assignment problems at the same design, one with the original link costs and the other with modified costs. The UE and perturbed link flows, together with linkwise partial derivatives, suffice to approximate the direct and indirect effects of capacity expansion without differentiating either the UE link-flow mapping or the traffic assignment iterations. 

Based on this smooth approximation, we develop a value function perturbation algorithm (VFPA).
For a fixed perturbation parameter, the approximation problem has a continuously differentiable but generally nonconvex objective and simple bound constraints.
We therefore apply a nonmonotone spectral projected gradient (SPG) method \citep{birgin_nonmonotone_2000} to compute an approximate stationary point.
The outer iteration reduces the perturbation parameter geometrically to improve the approximation of the overall objective and tightens the projected-gradient tolerance to reduce the stationarity residual.

Our contributions are threefold. First, we prove that the proposed approximation function is continuously differentiable even where the UE link-flow mapping is not. As the perturbation parameter decreases to zero, the approximation function converges uniformly and monotonically to the overall objective from below. Moreover, under some local regularity conditions, the gradient of the approximation function converges to that of the overall objective. Once the UE link flows are available, evaluating the gradient requires solving only one additional traffic assignment problem and computing linkwise partial derivatives. VFPA thus avoids two costly steps in classical path-based sensitivity analysis, namely identifying linearly independent equilibrium paths and solving a large linear system \citep{friesz_sensitivity_1990,yangbell2007}.
It also avoids the time and memory costs of backpropagation through traffic assignment iterations \citep{LiEtAl2026}.

Second, under local regularity conditions, we show that every accumulation point of the VFPA iterates is a first-order stationary point of the CNDP. Like the augmented Lagrangian (AL) and penalized sequential convex programming (PSCP) methods \citep{meng_equivalent_2001,guo_penalized_2025}, VFPA exploits the lower-level value function. However, the value-function reformulations underlying AL and PSCP violate standard constraint qualifications in nonlinear programming \citep{ye_optimality_1995}, limiting the applicability of standard convergence results. VFPA preserves the decision variables and feasible set of the CNDP. This enables us to exploit gradient consistency along convergent subsequences to establish first-order stationarity for the CNDP. 

Finally, we evaluate the performance of VFPA against six existing methods on three benchmark networks. The results show that VFPA attains the lowest observed total cost on all three networks. We also demonstrate the flexibility of VFPA by using three different traffic assignment solvers within the same algorithmic framework. Experiments on the Anaheim and Chicago--Sketch networks show that the choice of solver affects computational efficiency but has little impact on the final total cost.

The remainder of the paper is organized as follows. Section~\ref{sec:Literature} reviews existing methods for the CNDP. Section~\ref{subsec:problem} formulates the CNDP and motivates our approach. Section~\ref{sec:app} develops a smooth approximation of the overall objective and establishes uniform convergence and gradient consistency. Section~\ref{sec:Method} presents the proposed VFPA and analyzes its convergence. Section~\ref{sec:numerical} reports the numerical results, and Section~\ref{sec:Conclusion} concludes.

\section{Literature Review}
\label{sec:Literature}

The CNDP is strongly NP-hard even with affine link travel-time functions \citep{Gairing2017}. Despite this difficulty, many methods have proved effective in practice. We classify them by how they represent UE link flows. One approach searches over capacity expansions alone and uses traffic assignment to evaluate or approximate the resulting flows. The other treats capacity expansions and traffic flows as decision variables and explicitly imposes equilibrium constraints.

\subsection[Methods Based on the UE Link-Flow Mapping]{Methods Based on the UE Link-Flow Mapping}
\label{subsec:sensitivity}

Substituting the UE link-flow mapping into the planner's objective yields the overall objective as a function of capacity expansions alone. Some methods compare objective values at trial designs, while others use exact or approximate gradient information to determine search directions.

\citet{Abdulaal1979} applied the Hooke--Jeeves (HJ) direct search method to the CNDP, comparing trial designs by their overall objective values.
\citet{Suwansirikul1987} proposed the equilibrium decomposed optimization (EDO) heuristic, which decomposes the CNDP into interacting link-level subproblems. The Bolzano search variant of EDO uses the estimated signs of the partial derivatives of the overall objective to adjust capacity expansions on individual links.

Sensitivity analysis-based (SAB) methods compute or estimate UE link-flow sensitivities with respect to capacity expansions. When the UE link-flow mapping is differentiable, its Jacobian can be used to compute the gradient of the overall objective via the chain rule \citep{friesz_sensitivity_1990}. A challenge in computing this Jacobian is that multiple path-flow patterns can yield the same UE link-flow vector. Under suitable regularity conditions, one can address this nonuniqueness by differentiating a restricted equilibrium system based on linearly independent paths
\citep{tobin_sensitivity_1988,yangbell2007,chung_sensitivity_2014}.
As an alternative, \citet{CHO200031} showed that, under suitable regularity conditions, small perturbations of UE link flows can be characterized without path-flow variables.
Even when the UE link-flow mapping is nondifferentiable, directional derivatives may still exist \citep{patriksson_sensitivity_2004,josefsson_sensitivity_2007} and help determine a search direction \citep{chiou_generalized_2007,CHIOU20091386}. In the related problem of origin--destination demand estimation, \citet{LUNDGREN2008339} solved quadratic programs to approximate the Jacobian of UE link flows with respect to demand.

Computing UE link-flow sensitivities and evaluating trial designs during line search can both be costly.
Under strict complementarity, \citet{bar-gera_computational_2013} used paired alternative segments to formulate a compact linear system for these sensitivities and solved it iteratively.
To reduce the cost of line search, \citet{Wang2022} proposed an Euler-based approximation (EBA) method that uses UE link-flow sensitivities to estimate flows at candidate step sizes, avoiding a separate UE assignment for each trial design.

Another way to account for changes in UE link flows is to differentiate through traffic assignment iterations.
\citet{patwary_iterative_2023} used iterative backpropagation to update flow sensitivities as the assignment proceeded.
\citet{LiEtAl2026} applied reverse-mode automatic differentiation to the imitative logit iterations in their double-loop mirror descent (DolMD) method.
When many iterations are needed, storing intermediate results for backpropagation can require substantial memory.
To reduce memory use, \citet{yu_scalable_2026} unrolled fixed-point iterations without automatic differentiation. Starting at equilibrium allowed them to reuse intermediate results from a single iteration.
All three methods still require derivatives of the underlying update rules.

Our value function perturbation approach avoids differentiating either the UE link-flow mapping or the traffic assignment iterations.
We construct a smooth approximation of the overall objective and evaluate its gradient using linkwise partial derivatives and the solutions of two convex traffic assignment problems.
Since the two problems differ only in their link costs, we can use the same traffic assignment solver for both.

\subsection[Methods Based on Explicit Equilibrium Constraints]{Methods Based on Explicit Equilibrium Constraints}
\label{subsec:value}

A second class of methods retains traffic flows as decision variables alongside capacity expansions.
The resulting single-level formulations of the CNDP impose the UE conditions through a variational inequality, complementarity conditions, or a constraint based on the lower-level value function.

The variational inequality formulation includes one constraint for each feasible alternative flow. \citet{Marcotte1983} enforced this variational inequality by adding violated constraints as needed. \citet{LI20121144} developed a global optimization method for the CNDP by penalizing the associated gap function and solving a sequence of concave programs.

Complementarity conditions can be imposed at the path or link level. At the path level, only minimum-cost paths for each origin--destination pair can carry positive flow. \citet{Lim2002} proposed delayed path generation to avoid enumerating all paths in advance. \citet{WANG2010482} encoded path complementarity with binary variables and linearized link travel times to obtain a mixed-integer linear program. \citet{DuWang2016} recast the path-based formulation as a generalized geometric program and applied successive monomial approximations. \citet{Ban2006} formulated link--node complementarity conditions using destination-specific link flows and minimum travel costs from each node to each destination. They solved a sequence of nonlinear programs by progressively tightening a relaxation of these conditions.

For fixed capacity expansions, the optimality gap measures how much the lower-level objective at a feasible flow exceeds its minimum.
The value-function formulation enforces UE by setting this gap to zero.
The AL method of \citet{meng_equivalent_2001} uses Frank--Wolfe iterations to solve generally nonconvex subproblems in capacity expansions and flows.
The PSCP method of \citet{guo_penalized_2025} exploits the difference-of-convex structure of the gap and adds a proximal term to ensure strong convexity.
The weight of this term may require instance-specific tuning to keep the modified link costs nonnegative for Dijkstra's algorithm.

The proposed VFPA in this paper also uses the lower-level value function, but eliminates flows through partial minimization and optimizes over capacity expansions alone. It thus avoids applying Frank--Wolfe iterations to the nonconvex joint capacity--flow subproblems of AL. Moreover, VFPA requires no proximal regularization. Under standard assumptions, its modified link costs remain positive for every perturbation parameter $\varepsilon>0$.

\section{Problem Description and Motivation}
\label{subsec:problem}

Consider a directed transportation network $\gG=(\gN,\gA)$, where $\gN$ and $\gA$ denote the sets of nodes and directed links, respectively. Let $\gW$ be the set of origin--destination (OD) pairs, and let $\vd=(d_w)_{w\in\gW}$ denote the corresponding vector of fixed, strictly positive demands. We assume that each OD pair admits at least one directed path from its origin to its destination. For each $w\in\gW$, let $\gR_w$ be the finite set of simple directed paths for that pair, and let $\vh$ collect the corresponding path flows. Let $\mLambda$ and $\mDelta$ denote the OD--path and link--path incidence matrices, respectively. The vector of link flows is denoted by $\vv=(\evv_a)_{a\in\gA}$. The feasible link-flow set can then be written as
\begin{equation*}
\Omega
:=
\left\{
\vv \ \middle|\ 
\mDelta\vh=\vv,\
\mLambda\vh=\vd,\
\vh\geq\vzero
\right\}.
\end{equation*}
The set $\Omega$ is a nonempty compact polytope.

Let $\widehat{\gA}\subseteq\gA$ denote the set of links eligible for capacity expansion. For each $a\in\widehat{\gA}$, let $\evc_a$ denote the existing capacity and $\evy_a$ the additional capacity, so that the expanded capacity 
is $\evc_a+\evy_a$, and let $\emG_a(\evy_a)$ denote the corresponding expansion cost. We collect the capacity-expansion decisions into the vector $\vy=(\evy_a)_{a\in\widehat{\gA}}$, whose feasible set is
\begin{equation*}
\gY
:=
\left\{
\vy \ \middle|\
\vl\leq\vy\leq\vu
\right\}.
\end{equation*}
Here $\vzero\leq\vl\leq\vu<\infty$ componentwise. For each link $a\in\gA$, let $\evt_a(\evy_a,\evv_a)$ denote its travel time under capacity expansion $\evy_a$ and link flow $\evv_a$. For $a\in\gA\setminus\widehat{\gA}$, we set $\evt_a(\evy_a,\evv_a) = \evt_a(\evv_a)$. This convention allows the link travel-time functions to be written uniformly over all links in $\gA$. 

We impose the following standard smoothness, monotonicity, and convexity assumptions on the link travel-time functions. Let $\gZ$ be an open neighborhood of $\gY$ such that $\evc_a+\evy_a>0$ for every $\vy\in\gZ$ and $a\in\widehat{\gA}$.

\begin{assumption}\label{ass:link}
For each $a\in\gA$, the link travel time $\evt_a(\evy_a,\evv_a)$ is continuously differentiable. For each $\vy\in\gZ$, it is positive, convex, and strictly increasing in $\evv_a$ on $[0,\infty)$.
\end{assumption}

The Bureau of Public Roads (BPR) travel time function, widely used in traffic assignment studies \citep{BPR1964}, is given by
\begin{equation}\label{eq:bpr}
\evt_a(\evy_a,\evv_a)
=
\evt_{a,0}
\left[
1+\evb_a
\left(
\frac{\evv_a}{\evc_a+\evy_a}
\right)^4
\right],
\qquad a\in\gA,
\end{equation}
where $\evt_{a,0}>0$ is the free-flow travel time, $\evb_a>0$ is the congestion parameter, and $\evc_a>0$ is the existing capacity of link $a$. Clearly, this function satisfies Assumption~\ref{ass:link}.

Convexity and strict monotonicity in Assumption~\ref{ass:link} imply the following positivity property, which is used in the analysis of UE link-flow sensitivities.
\begin{proposition}\label{pro:positive-derivative}
Under Assumption~\ref{ass:link}, for every $\vy\in\gZ$, $a\in\gA$, and $\evv_a>0$, we have
\[
\frac{\partial\evt_a(\evy_a,\evv_a)}{\partial\evv_a}>0.
\]
\end{proposition}
\begin{proof}{Proof.}
See Appendix~\ref{app:proofs} in the Online Supplement.
\end{proof}

For a given capacity-expansion vector $\vy\in\gY$, travelers' route choices 
are assumed to satisfy Wardrop's UE principle~\citep{Wardrop1952}. 
The UE link-flow mapping $\vv^{l,*}(\cdot)$ assigns to each $\vy$ the UE link-flow vector given by the Beckmann formulation
\begin{equation}\label{eq:ue}
\vv^{l,*}(\vy)
:=
\arg\min_{\vv\in\Omega}
\evf(\vy,\vv),
\quad \text{where}\
\evf(\vy,\vv)
:=
\sum_{a\in\gA}
\int_{0}^{\evv_a}
\evt_a(\evy_a,\tau)\dif\tau.
\end{equation}
Under Assumption~\ref{ass:link}, the objective $\evf(\vy,\cdot)$ is 
strictly convex, and hence Problem~\eqref{eq:ue} admits a unique optimal 
link-flow vector, although the corresponding path-flow vector need not be unique.
At the resulting UE, no traveler can reduce their travel time by unilaterally changing routes.

Following the classical bilevel formulation of the CNDP 
\citep[e.g.,][]{Abdulaal1979,Marcotte1986}, the planner determines the capacity 
expansions $\vy$ at the upper level while accounting for the
resulting UE link-flow vector $\vv^{l,*}(\vy)$. The planner seeks to minimize the total travel time together with the capacity-expansion cost. Let $\theta>0$ 
denote the weight assigned to the total expansion cost. The upper-level 
objective function is defined as
\begin{equation*}
\emF(\vy,\vv)
:=
\sum_{a\in\gA}
\evv_a\evt_a(\evy_a,\evv_a)
+
\theta
\sum_{a\in\widehat{\gA}}
\emG_a(\evy_a),
\end{equation*}
where the first term represents the total travel time and the second term represents the 
weighted capacity-expansion cost, with each $\emG_a$ continuously differentiable on an open neighborhood of its feasible capacity interval and convex on that interval. The resulting CNDP is formulated as
\begin{equation}\label{cndp}
\min_{\vy\in\gY}\quad
\Phi(\vy)
:=
\emF\bigl(\vy,\vv^{l,*}(\vy)\bigr).
\end{equation}
We refer to $\Phi(\vy)$ as the \textit{overall objective function}. It is the upper-level objective $\emF(\vy,\vv)$ evaluated at the UE link-flow vector $\vv^{l,*}(\vy)$.

\subsection{Motivation}

Computing the gradient of the overall objective $\Phi$ via the chain rule requires differentiating the UE link-flow mapping $\vv^{l,*}(\cdot)$ with respect to capacity expansions.
One difficulty in establishing the differentiability of this mapping is that multiple equilibrium path-flow vectors may induce the same UE link-flow vector.
A standard approach in traffic equilibrium sensitivity analysis is to address this nonuniqueness by constructing a restricted equilibrium system using a maximal set of linearly independent equilibrium paths and applying the implicit function theorem to this system \citep{tobin_sensitivity_1988,YANG199755,patriksson_sensitivity_2004}.

To apply the implicit function theorem, we need the Jacobian of the restricted system to be nonsingular.
Proposition~\ref{pro:positive-derivative} guarantees positive curvature of the Beckmann objective on links with positive flow at UE.
The following local regularity condition ensures that every link on the selected paths carries positive flow at UE.

\begin{assumption}\label{ass:strict-complementarity}
Let $\bar{\vy}\in\gY$ and let
$\vv^*=\vv^{l,*}(\bar{\vy})$. There exists an equilibrium path-flow
vector $\vh^*$ inducing $\vv^*$ such that the path-space strict
complementarity condition holds; that is,
$\evh_{\evp}^*>0$ for every minimum-cost path
$\evp\in\gR_w$, $w\in\gW$.
\end{assumption}

Assumption~\ref{ass:strict-complementarity} allows for multiple equilibrium path-flow vectors. It suffices that one of them assigns positive flow to every minimum-cost path.
This condition ensures local stability of the equilibrium path structure. The positive curvature on the links of the selected paths, together with the linear independence of these paths, ensures that the Jacobian of the restricted system is nonsingular.

The following proposition summarizes the differentiability property of the UE link-flow mapping \citep[e.g.,][]{YANG199755,josefsson_sensitivity_2007}.

\begin{proposition}\label{pro:ue-differentiability}
Suppose that Assumption~\ref{ass:link} holds and that Assumption~\ref{ass:strict-complementarity} is satisfied at $\bar{\vy}\in\gY$. Then the UE link-flow mapping $\vv^{l,*}(\cdot)$ is continuously differentiable on an open neighborhood of $\bar{\vy}$ contained in $\gZ$.
\end{proposition}

Under Assumption~\ref{ass:link}, Proposition~\ref{pro:ue-differentiability} yields the following chain-rule expression for the gradient of the overall objective function at any capacity-expansion vector satisfying Assumption~\ref{ass:strict-complementarity}.
\begin{equation}\label{eq:gradient-Phi}
\nabla \Phi(\vy) =\nabla_1 \emF\bigl(\vy,\vv^{l,*}(\vy)\bigr)
+
\nabla \vv^{l,*}(\vy)\,
\nabla_2 \emF\bigl(\vy,\vv^{l,*}(\vy)\bigr),
\end{equation}
where \(\nabla_1\emF\) and \(\nabla_2\emF\) denote the column gradients of \(\emF\) with respect to its first and second arguments, respectively, and \(\nabla\vv^{l,*}(\vy)\) denotes the transpose of the Jacobian of the UE link-flow mapping at $\vy$. In~\eqref{eq:gradient-Phi}, the first term captures the
direct effect of capacity expansions on the upper-level
objective when link flows are held fixed. The second term
captures the indirect effect of capacity expansions through changes in UE link flows.

Even under the conditions of Proposition~\ref{pro:ue-differentiability}, evaluating the indirect-effect term in~\eqref{eq:gradient-Phi} can be computationally demanding. As discussed by \citet{LiEtAl2026}, the restricted-equilibrium approach involves both identifying a maximal set of independent equilibrium paths and solving the resulting sensitivity system. With $m$ selected paths and $|\gW|$ OD pairs, its KKT matrix has order $N_s:=m+|\gW|$. A conventional dense factorization requires $O(N_s^3)$ arithmetic operations and $O(N_s^2)$ storage. The resulting time and memory requirements can therefore be substantial even when only a few capacity-expansion variables are present, since $N_s$ is governed by the equilibrium representation and the OD structure. This sensitivity computation adds to the cost of the UE assignment at successive capacity updates.

These computational costs motivate the continuously differentiable approximation developed in the next section. Its gradient can be evaluated from two traffic assignment solutions without explicitly computing UE link-flow sensitivities.

\section[Value Function Perturbation]{Value Function Perturbation}\label{sec:app}

We construct a smooth approximation of $\Phi$ using a forward difference quotient of the perturbed lower-level value function and establish its uniform convergence. We then derive a gradient formula that avoids explicit computation of UE link-flow sensitivities and establish conditions for gradient consistency.

\subsection{Construction and Approximation Properties}
\label{subsec:construction}

Recall that the overall objective evaluates the upper-level objective at the UE link-flow vector for each design, so that
\[
\Phi(\vy)=\emF\bigl(\vy,\vv^{l,*}(\vy)\bigr).
\] 
As discussed in Section~\ref{subsec:problem}, explicitly computing the Jacobian of the UE link-flow mapping can be costly on large networks.

To avoid this difficulty, we seek an alternative representation of $\Phi$ that allows its gradient to be approximated without differentiating the UE link-flow mapping. Specifically, for each $\vy\in\gZ$, define the lower-level value function
\[
\varphi(\vy)
:=
\min_{\vv\in\Omega}\evf(\vy,\vv).
\]
We then introduce a perturbed lower-level value function
\begin{equation}\label{eq:perturbed-value}
\Psi(\vy,\varepsilon)
:=
\min_{\vv\in\Omega}
\left\{
\evf(\vy,\vv)
+
\varepsilon\emF(\vy,\vv)
\right\},
\qquad
\varepsilon\geq0.
\end{equation}
At $\varepsilon=0$, the minimization problem in~\eqref{eq:perturbed-value} reduces to the UE problem~\eqref{eq:ue}, so that $\Psi(\vy,0)=\varphi(\vy)$.
Under Assumption~\ref{ass:link}, its unique minimizer is the UE link-flow vector $\vv^{l,*}(\vy)$.
Danskin's theorem therefore yields
\begin{equation}\label{eq:Phi-perturbed-derivative}
\left.
\frac{\partial\Psi(\vy,\varepsilon)}
{\partial\varepsilon}
\right|_{\varepsilon=0^+}=
\emF\bigl(\vy,\vv^{l,*}(\vy)\bigr)=
\Phi(\vy).
\end{equation}
Thus, the overall objective function $\Phi$ can be characterized as the directional derivative of the perturbed lower-level value function with respect to $\varepsilon$ at zero.

Motivated by~\eqref{eq:Phi-perturbed-derivative}, we approximate
$\Phi$ by a forward difference quotient of $\Psi$ at
$\varepsilon=0$ with step size $1/\rho$.
For $\rho>0$, using~\eqref{eq:perturbed-value}, we obtain
\begin{equation}\label{appfun}
\Phi_\rho(\vy)
:= \rho\bigl[\Psi(\vy,1/\rho)-\Psi(\vy,0)\bigr]
= \min_{\vv\in\Omega}\emG_\rho(\vy,\vv),
\qquad \vy\in\gZ,
\end{equation}
where
$
\emG_\rho(\vy,\vv)
:=\emF(\vy,\vv)
+\rho\bigl(\evf(\vy,\vv)-\varphi(\vy)\bigr).
$
Here, $\rho$ can be seen as a penalty parameter for the lower-level optimality gap.
The resulting approximation problem is
\begin{equation}\label{p-penaltyapp}
\min_{\vy\in\gY}\ \Phi_\rho(\vy).
\end{equation}

For each fixed $\vy\in\gY$, the forward difference quotient defining $\Phi_\rho(\vy)$ converges to $\Phi(\vy)$ as $\rho\to\infty$ by~\eqref{eq:Phi-perturbed-derivative}.
Since the proposed approach updates capacity expansions as $\rho$ increases, we seek a convergence guarantee that holds uniformly over $\gY$.
We first characterize the flow that attains the minimum in~\eqref{appfun}.
For each $\vy\in\gZ$, Assumption~\ref{ass:link} implies that $\emF(\vy,\cdot)$ is convex and $\evf(\vy,\cdot)$ is strictly convex on $\Omega$. Thus, for every $\rho>0$, the minimum in~\eqref{appfun} is uniquely attained at
\begin{equation}\label{p:perturbed-flow-rho}
\vv_\rho(\vy):=\arg\min_{\vv\in\Omega}\emG_\rho(\vy,\vv).
\end{equation}
For each fixed $\vy$, the objectives in~\eqref{eq:perturbed-value} and~\eqref{p:perturbed-flow-rho} differ only by a positive scaling and an additive constant when $\varepsilon=1/\rho$.
Thus, $\vv_\rho(\vy)$ is the perturbed link-flow vector corresponding to $\varepsilon=1/\rho$, and $\Phi_\rho(\vy)=\emG_\rho(\vy,\vv_\rho(\vy))$.

For any $\vy\in\gY$, the lower-level optimality gap $\evf(\vy,\vv)-\varphi(\vy)$ is nonnegative for every feasible flow by the definition of $\varphi(\vy)$. Hence, increasing $\rho$ cannot decrease the minimum in~\eqref{appfun}.
At the UE link-flow vector $\vv^{l,*}(\vy)$, the gap vanishes, so that $\emG_\rho(\vy,\vv^{l,*}(\vy))=\Phi(\vy)$. It follows that for $0<\rho_1\leq\rho_2$,
\begin{equation}\label{eq:monotone-lower-bound}
\Phi_{\rho_1}(\vy)\leq\Phi_{\rho_2}(\vy)\leq\Phi(\vy).
\end{equation}
Thus, the pointwise convergence of $\Phi_\rho$ to $\Phi$ is monotone from below. The following theorem shows that this convergence is uniform over $\gY$ and that the perturbed link flows converge uniformly to the UE link flows.

\begin{theorem}[Uniform convergence]\label{thm:uniform-convergence}
Suppose that Assumption~\ref{ass:link} holds. As $\rho\to\infty$,
\[
\sup_{\vy\in\gY}
\left\|\vv_\rho(\vy)-\vv^{l,*}(\vy)\right\|
\longrightarrow0,\quad \sup_{\vy\in\gY}
\left|\Phi_\rho(\vy)-\Phi(\vy)\right|
\longrightarrow0.
\]
Moreover, if $\{\vy^k\}\subseteq\gY$ and $\rho_k\to\infty$, then the sequence $\{(\vy^k,\vv_{\rho_k}(\vy^k))\}$ has at least one accumulation point. Every such point $(\bar{\vy},\bar{\vv})$ satisfies $\bar{\vv}=\vv^{l,*}(\bar{\vy})$.
\end{theorem}

\begin{proof}{Proof.}
See Appendix~\ref{app:proofs} in the Online Supplement.
\end{proof}

\subsection{Differentiability of the Approximation Function}
\label{subsec:gradient-penalized-value-function}

To derive the gradient formula for the approximation function $\Phi_\rho$, we recall the following result on the lower-level value function $\varphi$ (see, e.g.,
\citealp[Property~2 and Theorem~3 in Appendix~A]{meng_equivalent_2001} and
\citealp[Proposition~2]{guo_penalized_2025}).

\begin{lemma}\label{lem1}
Under Assumption~\ref{ass:link}, Problem~\eqref{eq:ue} yields a unique UE link-flow vector $\vv^{l,*}(\vy)$ for every $\vy\in\gZ$. Moreover, the value function $\varphi$ is
continuously differentiable on $\gZ$, with
\begin{equation*}
\nabla\varphi(\vy)=
\nabla_1\evf
\bigl(\vy,\vv^{l,*}(\vy)\bigr)=
\left(
\int_0^{\evv_a^{l,*}(\vy)}
\frac{\partial\evt_a(\evy_a,w)}
{\partial\evy_a}\dif w
\right)_{a\in\widehat{\gA}}.
\end{equation*}
\end{lemma}

Lemma~\ref{lem1} ensures that the function $\emG_\rho$ in~\eqref{appfun} has continuous partial derivatives with respect to capacity expansions. Together with the uniqueness of the perturbed link-flow vector established in Section~\ref{subsec:construction}, this allows us to apply Danskin's theorem to the partial minimization in~\eqref{appfun}. We then obtain the following differentiability result and explicit gradient formula.

\begin{proposition}\label{pro:Phi}
Under Assumption~\ref{ass:link}, for every $\rho>0$, the function
$\Phi_\rho$ is continuously differentiable on $\gZ$, with gradient
\begin{equation}\label{eq:gradient-Phi-rho}
\begin{aligned}
\nabla\Phi_\rho(\vy)
=
&
\nabla_1\emF
\bigl(\vy,\vv_\rho(\vy)\bigr)+
\rho
\left[
\nabla_1\evf
\bigl(\vy,\vv_\rho(\vy)\bigr)
-
\nabla_1\evf
\bigl(\vy,\vv^{l,*}(\vy)\bigr)
\right].
\end{aligned}
\end{equation}
\end{proposition}

\begin{proof}{Proof.}
See Appendix~\ref{app:proofs} in the Online Supplement.
\end{proof}

Proposition~\ref{pro:Phi} provides a way to evaluate $\nabla\Phi_\rho(\vy)$ through two traffic assignment solutions. For a fixed capacity-expansion vector $\vy$, we first solve the UE problem~\eqref{eq:ue}, with link costs $\evt_a(\evy_a,\evv_a)$, to obtain the UE link-flow vector $\vv^{l,*}(\vy)$. We then solve the perturbed flow problem~\eqref{p:perturbed-flow-rho} for $\vv_\rho(\vy)$. Since the expansion cost and $\varphi(\vy)$ are constant with respect to flow, differentiating $\emG_\rho$ with respect to the link flows gives the modified link costs
\begin{equation}\label{eq:modified-assignment-cost}
\widetilde t_{a,\rho}(\evy_a,\evv_a)
=(1+\rho)\evt_a(\evy_a,\evv_a)
+\evv_a\frac{\partial\evt_a(\evy_a,\evv_a)}{\partial\evv_a},
\qquad a\in\gA.
\end{equation}
Under Assumption~\ref{ass:link}, these modified costs are positive and strictly increasing in the link flow $\evv_a$. Thus, the perturbed flow problem is also a Beckmann-type assignment problem and can be solved using existing traffic assignment algorithms with the link costs in~\eqref{eq:modified-assignment-cost}. Given these two link-flow vectors, evaluating~\eqref{eq:gradient-Phi-rho} requires only the partial gradients of $\emF$ and $\evf$ with respect to capacity expansions. Neither the UE link-flow mapping nor the perturbed link-flow mapping needs to be differentiated.

\subsection{Gradient Consistency}
\label{subsec:gradient-consistency}

Theorem~\ref{thm:uniform-convergence} establishes uniform convergence of both the perturbed link flows and the approximate objective values. These results alone do not guarantee convergence of gradients. 

Recall from Proposition~\ref{pro:ue-differentiability}
that, under Assumptions~\ref{ass:link} and~\ref{ass:strict-complementarity}, the
UE link-flow mapping is locally continuously differentiable.
Consequently, the gradient of the overall objective function $\Phi$ can be expressed through the chain
rule as in~\eqref{eq:gradient-Phi}.

By Theorem~\ref{thm:uniform-convergence} and the continuity of $\nabla_1\emF$, the first term in~\eqref{eq:gradient-Phi-rho} converges to the direct-effect term in~\eqref{eq:gradient-Phi}.
The convergence of the second term is less immediate, since the difference in brackets tends to zero while $\rho$ tends to infinity.
The following theorem shows that, under an additional local smoothness condition on the link travel-time functions, the second term converges to the indirect-effect term in~\eqref{eq:gradient-Phi}.

\begin{theorem}\label{thm:gradient-consistency}
Let $\bar{\vy}\in\gY$ be fixed. Suppose that Assumption~\ref{ass:link} holds and that Assumption~\ref{ass:strict-complementarity} is satisfied at $\bar{\vy}$. In addition, suppose that the link travel-time functions
are twice continuously differentiable in a neighborhood
of $(\bar{\vy},\vv^{l,*}(\bar{\vy}))$.
Then
\begin{equation}\label{eq:gradient-consistency}
\lim_{\rho\to\infty}\nabla\Phi_\rho(\bar{\vy})=\nabla\Phi(\bar{\vy}).
\end{equation}
More specifically,
\begin{equation}\label{eq:penalty-sensitivity-limit}
\lim_{\rho\to\infty}
\rho
\Bigl[
\nabla_1\evf
\bigl(\bar{\vy},\vv_\rho(\bar{\vy})\bigr)
-
\nabla_1\evf
\bigl(\bar{\vy},\vv^{l,*}(\bar{\vy})\bigr)
\Bigr]=
\nabla\vv^{l,*}(\bar{\vy})
\nabla_2\emF(\bar{\vy},\vv^{l,*}(\bar{\vy})).
\end{equation}
\end{theorem}

\begin{proof}{Proof.}
See Appendix~\ref{app:proofs} in the Online Supplement.
\end{proof}

The significance of \eqref{eq:penalty-sensitivity-limit} is that the indirect effect of capacity expansions can be captured by perturbing the lower-level objective while keeping the capacity-expansion vector fixed. This allows us to approximate $\nabla\Phi(\bar{\vy})$ without differentiating either the UE link-flow mapping or the traffic assignment iterations.

For bilevel problems with an unconstrained lower level, \citet[Lemma~3.1]{KwonEtAl2023} derived a gradient formula analogous to~\eqref{eq:gradient-Phi-rho} under uniform strong convexity of the lower-level objective and
additional smoothness and boundedness assumptions. In the CNDP, flows are constrained to the polytope $\Omega$, and the Beckmann objective need not be strongly convex. Using a restricted equilibrium system, we establish pointwise gradient consistency under the local regularity and smoothness conditions of
Theorem~\ref{thm:gradient-consistency}.

\section[The Value Function Perturbation Algorithm and Its Convergence]{The Value Function Perturbation Algorithm and Its Convergence}\label{sec:Method}

The proposed VFPA consists of two nested iterations. The inner iteration applies a nonmonotone spectral projected gradient (SPG) method to the approximation problem~\eqref{p-penaltyapp}. The outer iteration progressively increases $\rho$ and tightens the projected-gradient tolerance.

\subsection{A Spectral Projected Gradient Method for Problem \texorpdfstring{\eqref{p-penaltyapp}}{(\getrefnumber{p-penaltyapp})}}
\label{subsec:spg}

For each fixed $\rho>0$, Proposition~\ref{pro:Phi} ensures that $\Phi_\rho$ is continuously differentiable.
The nonmonotone SPG method of \citet{birgin_nonmonotone_2000} is particularly well suited to Problem~\eqref{p-penaltyapp}.
Projection onto the box $\gY$ has a closed-form expression, and the nonmonotone line search can reduce the number of costly traffic assignment solves.
Algorithm~\ref{alg:VFPA-SPG2} in Appendix~\ref{app:proofs} gives the full procedure.

Let $P_{\gY}$ denote the Euclidean projection onto $\gY$. A point $\vy\in\gY$ is stationary for Problem~\eqref{p-penaltyapp} if and only if $P_{\gY}(\vy-\nabla\Phi_\rho(\vy))=\vy$. At iteration $k$, let $\vg^k=\nabla\Phi_\rho(\vy^k)$. For a prescribed tolerance $\eta\geq0$, we stop when the projected-gradient residual satisfies $\|P_{\gY}(\vy^k-\vg^k)-\vy^k\|_\infty\leq\eta$.
Otherwise, we search along $\vd^k=P_{\gY}(\vy^k-\alpha_k\vg^k)-\vy^k$, where $\alpha_k$ is the safeguarded Barzilai--Borwein steplength. Since $\vy^k$ and $\vy^k+\vd^k$ both belong to the convex set $\gY$, all trial points $\vy^k+\lambda\vd^k$ with $\lambda\in[0,1]$ remain feasible without further projection. For a fixed integer $M\geq1$, the line search uses the maximum of the most recent $\min\{k+1,M\}$ objective values as its reference value. For $M>1$, this allows occasional increases in $\Phi_\rho$ and can reduce backtracking.

The continuous differentiability of $\Phi_\rho$ and the compactness and convexity of $\gY$ allow us to apply the convergence result of \citet{birgin_nonmonotone_2000}.

\begin{theorem}\label{thm:SPG2}
For each fixed $\rho>0$, Algorithm~\ref{alg:VFPA-SPG2} is well defined. If $\eta=0$, it either terminates at a stationary point of Problem~\eqref{p-penaltyapp} or generates an infinite sequence in $\gY$ whose accumulation points are all stationary. If $\eta>0$, it terminates after finitely many iterations with projected-gradient residual at most $\eta$.
\end{theorem}
\begin{proof}{Proof.}
See Appendix~\ref{app:proofs} in the Online Supplement.
\end{proof}

\subsection{The VFPA}
\label{subsec:outer-penalty}

Algorithm~\ref{alg:CNDP-framework} summarizes VFPA.
At outer iteration $r$, SPG computes an approximate stationary point of Problem~\eqref{p-penaltyapp} with $\rho=\rho^r$ and projected-gradient tolerance $\eta_r$.
For $r\geq1$, we initialize SPG with the capacity-expansion vector returned at the preceding outer iteration.
We can also reuse the UE and perturbed link flows as warm starts both within and between outer iterations.

At the end of each outer iteration, we set $\rho^{r+1}=\tau\rho^r$ for a fixed $\tau>1$.
This reduces the perturbation parameter from $\varepsilon_r=1/\rho^r$ to $\varepsilon_{r+1}=\varepsilon_r/\tau$.
We choose positive tolerances $\eta_r\to0$ to reduce the projected-gradient residual.
By Theorem~\ref{thm:SPG2}, each inner solve terminates with a vector in $\gY$, so Algorithm~\ref{alg:CNDP-framework} is well defined.
For the asymptotic analysis, we state the outer loop without a stopping criterion and study its limiting behavior as $\rho^r\to\infty$ and $\eta_r\to0$. A finite-tolerance stopping rule is introduced below.

\begin{algorithm}[!ht]
\normalsize
\DontPrintSemicolon
\SetAlgoVlined
\caption{Value Function Perturbation Algorithm (VFPA)}
\label{alg:CNDP-framework}
\KwIn{$\vy^0\in\gY$, $\rho^0>0$, $\tau>1$, positive tolerances $\eta_r\to0$, and the SPG parameters in Algorithm~\ref{alg:VFPA-SPG2}}
\For{$r=0,1,\ldots$}{
    Run SPG (Algorithm~\ref{alg:VFPA-SPG2}) with $\rho=\rho^r$, initial point $\vy^r$, and tolerance $\eta_r$, obtaining $\vy_{\rho^r}$ such that
    $\|P_{\gY}(\vy_{\rho^r}-\nabla\Phi_{\rho^r}(\vy_{\rho^r}))-\vy_{\rho^r}\|_\infty\leq\eta_r$\;
    Set $\rho^{r+1}\gets\tau\rho^r$ and $\vy^{r+1}\gets\vy_{\rho^r}$\;
}
\end{algorithm}

\vspace*{-5pt}

Let $\vv_{\rho^r}^u:=\vv_{\rho^r}(\vy_{\rho^r})$ denote the perturbed link-flow vector at outer iteration $r$. Define the lower-level optimality gap at this iterate by $
\Delta^r:=
\evf(\vy_{\rho^r},\vv_{\rho^r}^u)
-\varphi(\vy_{\rho^r}).$ By the definition of $\varphi$, this gap $\Delta^r$ is nonnegative and vanishes if and only if $\vv_{\rho^r}^u$ is the UE link-flow vector for $\vy_{\rho^r}$. It therefore serves to assess equilibrium feasibility of $(\vy_{\rho^r},\vv_{\rho^r}^u)$.

For prescribed feasibility and stationarity tolerances $\epsilon>0$ and $\eta_*>0$, we check whether $\Delta^r\leq\epsilon$ and $\eta_r\leq\eta_*$ before updating $\rho$.
If both tests hold, we return $(\vy_{\rho^r},\vv_{\rho^r}^u)$. Otherwise, we continue with the next outer iteration.
The projected-gradient residual measures stationarity for Problem~\eqref{p-penaltyapp} at $\rho=\rho^r$, while $\Delta^r$ measures the violation of lower-level optimality and serves as an indirect indicator of the
objective approximation error.

\subsection{Convergence Analysis}
\label{subsec:outer-convergence}

In this section, we first show that VFPA attains prescribed feasibility and stationarity tolerances in finitely many outer iterations. We then show that, under local regularity and smoothness conditions, accumulation points of the generated sequence are stationary for the CNDP.

To express the optimality condition for the perturbed
flow problem, we use the normal cone to the feasible
flow set $\Omega$. For a nonempty closed convex set $S$ and $x\in S$, the normal cone to $S$ at $x$ is defined by $\gN_S(x):=\{z:\langle z,u-x\rangle\leq0\ \forall u\in S\}$.

\begin{theorem}[Approximate stationarity]\label{thm:main}
For any tolerances $\epsilon>0$ and $\eta_*>0$, Algorithm~\ref{alg:CNDP-framework}, equipped with the stopping tests $\Delta^r\leq\epsilon$ and $\eta_r\leq\eta_*$, terminates at a finite stage $r$ and returns a pair $(\vy_{\rho^r},\vv_{\rho^r}^u)$. Define
\begin{equation*}
\vq^r:=\nabla\Phi_{\rho^r}(\vy_{\rho^r})=\nabla_1\emF(\vy_{\rho^r},\vv_{\rho^r}^u)+\rho^r\left[\nabla_1\evf(\vy_{\rho^r},\vv_{\rho^r}^u)
-\nabla_1\evf\bigl(\vy_{\rho^r},\vv^{l,*}(\vy_{\rho^r})\bigr)\right].
\end{equation*}
The returned pair satisfies
\begin{equation}\label{thm:appkkt}
\begin{aligned}
&\|P_{\gY}(\vy_{\rho^r}-\vq^r)-\vy_{\rho^r}\|_\infty\leq\eta_r\leq\eta_*,\\
&\vzero\in\nabla_2\emF(\vy_{\rho^r},\vv_{\rho^r}^u)
+\rho^r\nabla_2\evf(\vy_{\rho^r},\vv_{\rho^r}^u)
+\gN_\Omega(\vv_{\rho^r}^u),\\
&(\vy_{\rho^r},\vv_{\rho^r}^u)\in\gY\times\Omega,
\qquad 0\leq\Delta^r\leq\epsilon.
\end{aligned}
\end{equation}
\end{theorem}
\begin{proof}{Proof.}
See Appendix~\ref{app:proofs} in the Online Supplement.
\end{proof}

To interpret the stationarity conditions
in Theorem~\ref{thm:main}, consider the joint capacity--flow problem
\begin{equation}\label{p-penalty}
\min_{\vy\in\gY,\,\vv\in\Omega}\emG_\rho(\vy,\vv).
\end{equation}
By~\eqref{appfun}, minimizing over flows for each fixed design reduces Problem~\eqref{p-penalty} to Problem~\eqref{p-penaltyapp}. For $\rho=\rho^r$, the first condition in~\eqref{thm:appkkt} bounds the projected-gradient residual for capacity expansions. Since $\emG_{\rho^r}(\vy_{\rho^r},\cdot)$ is strictly convex on $\Omega$, the second condition guarantees that $\vv_{\rho^r}^u$ is the unique optimal flow for the given capacity-expansion vector $\vy_{\rho^r}$. Together, these conditions establish approximate stationarity of the returned pair for Problem~\eqref{p-penalty}.

To relate these conditions in~\eqref{thm:appkkt} to the CNDP, recall that in the standard value function reformulation \citep{Dempe2002,dempe_bilevel_2013}, a feasible flow
satisfies the UE condition if and only if
$\evf(\vy,\vv)-\varphi(\vy)\leq0$.
The last condition in~\eqref{thm:appkkt} bounds the
violation of this constraint by $\epsilon$.
Relaxing the constraint by the attained gap $\Delta^r$
makes it active at the returned pair, yielding the
following KKT interpretation.

\begin{proposition}[KKT interpretation]\label{prop:relaxed-kkt}
For the pair returned in Theorem~\ref{thm:main}, fix $\delta_r:=\Delta^r\in[0,\epsilon]$. Then $(\vy_{\rho^r},\vv_{\rho^r}^u)$ is an approximate KKT point of
\vspace*{-2pt}
\begin{equation}\label{eq:relaxed-value-formulation}
\begin{aligned}
\min_{\vy\in\gY,\,\vv\in\Omega}\quad&\emF(\vy,\vv)\\
\text{\rm s.t.}\quad&\evf(\vy,\vv)-\varphi(\vy)\leq\delta_r.
\end{aligned}
\end{equation}
\vspace*{-2pt}
All KKT conditions hold exactly except for capacity stationarity, whose projected-gradient residual is at most $\eta_*$ as in~\eqref{thm:appkkt}. If this residual is zero, the pair satisfies the exact KKT conditions.
\end{proposition}
\begin{proof}{Proof.}
See Appendix~\ref{app:proofs} in the Online Supplement.
\end{proof}

Theorem~\ref{thm:main} and Proposition~\ref{prop:relaxed-kkt} hold without Assumption~\ref{ass:strict-complementarity}. As the outer iteration continues, both $\Delta^r$ and $\eta_r$ tend to zero, but the multipliers $\rho^r$ associated with the relaxed value function constraint in~\eqref{eq:relaxed-value-formulation} diverge. Consequently, directly taking limits in the approximate KKT conditions for the relaxed problem does not establish first-order stationarity of accumulation points for the CNDP.

To establish first-order stationarity of
accumulation points, we exploit gradient consistency and
the vanishing projected-gradient residual.
Theorem~\ref{thm:gradient-consistency} establishes gradient
consistency at a fixed design.
Since the capacity-expansion vector $\vy_{\rho^r}$ may
vary with $r$, the following lemma extends this result
to any convergent subsequence of the capacity iterates
whose limit satisfies the same local regularity and
smoothness conditions.

\begin{lemma}[Sequential gradient consistency]\label{lem:sequential-gradient-consistency}
Let $\bar{\vy}$ be an accumulation point of $\{\vy_{\rho^r}\}$. Suppose that Assumption~\ref{ass:link} holds and that Assumption~\ref{ass:strict-complementarity} is satisfied at $\bar{\vy}$. Suppose also that the link travel-time functions are twice continuously differentiable in a neighborhood
of $(\bar{\vy},\vv^{l,*}(\bar{\vy}))$. Then for every subsequence with $r_j\to\infty$ and $\vy_{\rho^{r_j}}\to\bar{\vy}$, we have
\vspace*{-2pt}
\begin{equation*}
\nabla\Phi_{\rho^{r_j}}(\vy_{\rho^{r_j}})
\longrightarrow\nabla\Phi(\bar{\vy}).
\end{equation*}
\end{lemma}
\begin{proof}{Proof.}
See Appendix~\ref{app:proofs} in the Online Supplement.
\end{proof}

\begin{theorem}[Stationarity for the CNDP]\label{thm:regular-stationarity}
Let $\{\vy_{\rho^r}\}$ be a sequence generated by Algorithm~\ref{alg:CNDP-framework} and $\bar{\vy}$ be an accumulation point. Suppose that all assumptions in Lemma~\ref{lem:sequential-gradient-consistency} are satisfied. Then $\bar{\vy}$ is a first-order stationary point of the original CNDP~\eqref{cndp}.
Specifically,
\vspace*{-2pt}
\begin{equation}\label{eq:original-CNDP-stationarity}
P_{\gY}\bigl(\bar{\vy}-\nabla\Phi(\bar{\vy})\bigr)
=\bar{\vy}.
\end{equation}
\end{theorem}
\begin{proof}{Proof.}
See Appendix~\ref{app:proofs} in the Online Supplement.
\end{proof}

Theorem~\ref{thm:regular-stationarity}
allows inexact solutions of the capacity subproblems
but assumes exact gradient evaluations.
In practice, solving the UE and perturbed flow problems
to finite accuracy yields an approximate gradient
$\widetilde{\vg}^{\,r}$.
Under the same regularity and smoothness conditions,
the stationarity conclusion remains valid if both
the projected-gradient residual computed with
$\widetilde{\vg}^{\,r}$ and the gradient error
$\|\widetilde{\vg}^{\,r}
-\nabla\Phi_{\rho^r}(\vy_{\rho^r})\|_2$
converge to zero.
By the nonexpansiveness of $P_{\gY}$, these conditions
ensure that the projected-gradient residual computed
with the exact gradient also converges to zero.

\section{Numerical Study}\label{sec:numerical}

We evaluate the solution quality and computational efficiency of VFPA on three benchmark networks.
The Sioux Falls, Anaheim, and Chicago--Sketch networks have 76, 914, and 2,950 links, respectively (Table~\ref{tab:network-characteristics} in the Online Supplement). We obtain the network data and original OD demands from the Transportation Networks for Research repository \citep{transportation_networks}.

All instances use the BPR travel time function in~\eqref{eq:bpr} and the quadratic capacity-expansion cost $\sum_{a\in\widehat{\gA}}\eve_a\evy_a^2$.
Following \citet{Suwansirikul1987}, we set $\theta=0.001$ as the weight of the capacity-expansion cost relative to total travel time cost. For Sioux Falls, we use the expandable links and expansion-cost coefficients reported in
\citet{Suwansirikul1987}. For Anaheim and Chicago--Sketch, we construct the sets of expandable links as follows. We first compute the UE link flows under threefold demand with no capacity expansion and select the $10\%$ of links with the highest flow-to-capacity ratios as expansion candidates. The associated expansion-cost coefficients for these two networks are generated using the same formula, uniform distribution, and parameter ranges as \citet{guo_penalized_2025}. 

We benchmark VFPA against six methods reviewed in Section~\ref{sec:Literature}: HJ, EDO, AL, EBA, PSCP, and DolMD. For HJ, EDO, AL, EBA, and PSCP, we base our implementations on the code released by \citet{guo_penalized_2025} and use the inexact sequential minimal optimization (ISMO) algorithm of \citet{DiLorenzo2015} for the UE subproblems. Unless otherwise stated, VFPA also uses ISMO for its UE and perturbed flow subproblems. For DolMD, we build on the code released by \citet{LiEtAl2026} and retain its imitative logit iterations, since its gradient estimates are obtained by differentiating through these iterations.

To ensure a consistent comparison, we reevaluate the capacity-expansion decisions returned by all methods using a common UE relative gap tolerance within each network. The UE relative gap provides a normalized measure of violation of the variational inequality characterizing UE and is defined as
\vspace*{-2pt}
\begin{equation}\label{eq:ue-relative-gap}
\operatorname{R}_{\mathrm{gap}}(\vy,\vv)
:=
\frac{\evt(\vy,\vv)^\top\vv
-\min_{\vv'\in\Omega}\evt(\vy,\vv)^\top\vv'}
{\evt(\vy,\vv)^\top\vv}.
\end{equation}
For a feasible flow $\vv\in\Omega$, this quantity is nonnegative and vanishes if and only if $\vv$ satisfies the UE conditions.

All computations run on Windows 11 with a 3.4 GHz Intel Core i7-14700KF processor and 64 GB of RAM. Appendix~\ref{app:Parameter} reports the parameter settings for all methods.

On the Sioux Falls network with the original OD demands, VFPA attains the lowest total cost ($80.749$) and the shortest computation time ($1.11$ seconds) among the seven methods. Appendix~\ref{subsec:sioux-falls} reports the
full comparison and shows how the approximate objective and the lower-level optimality gap evolve over outer iterations.

\subsection{Numerical Comparison on Anaheim and Chicago--Sketch}
\label{subsec:large-networks}

To assess solution quality and computational efficiency under heavier congestion, we triple the original OD demands on Anaheim and Chicago--Sketch. For each network, all methods use the expandable-link set defined above and initialize each capacity-expansion variable at half its upper bound.

To compare solution improvement over a common time horizon within each network and avoid the influence of differing outer stopping criteria, we disable the outer convergence tests while retaining the inner stopping conditions. Guided by the computation times reported in the literature, we assign each method a relatively long time budget of $1{,}000$ seconds on Anaheim and $2{,}000$ seconds on Chicago--Sketch.

\begin{figure}[!ht]
\FIGURE
{\vspace{-7pt}\includegraphics[width=0.58\textwidth]{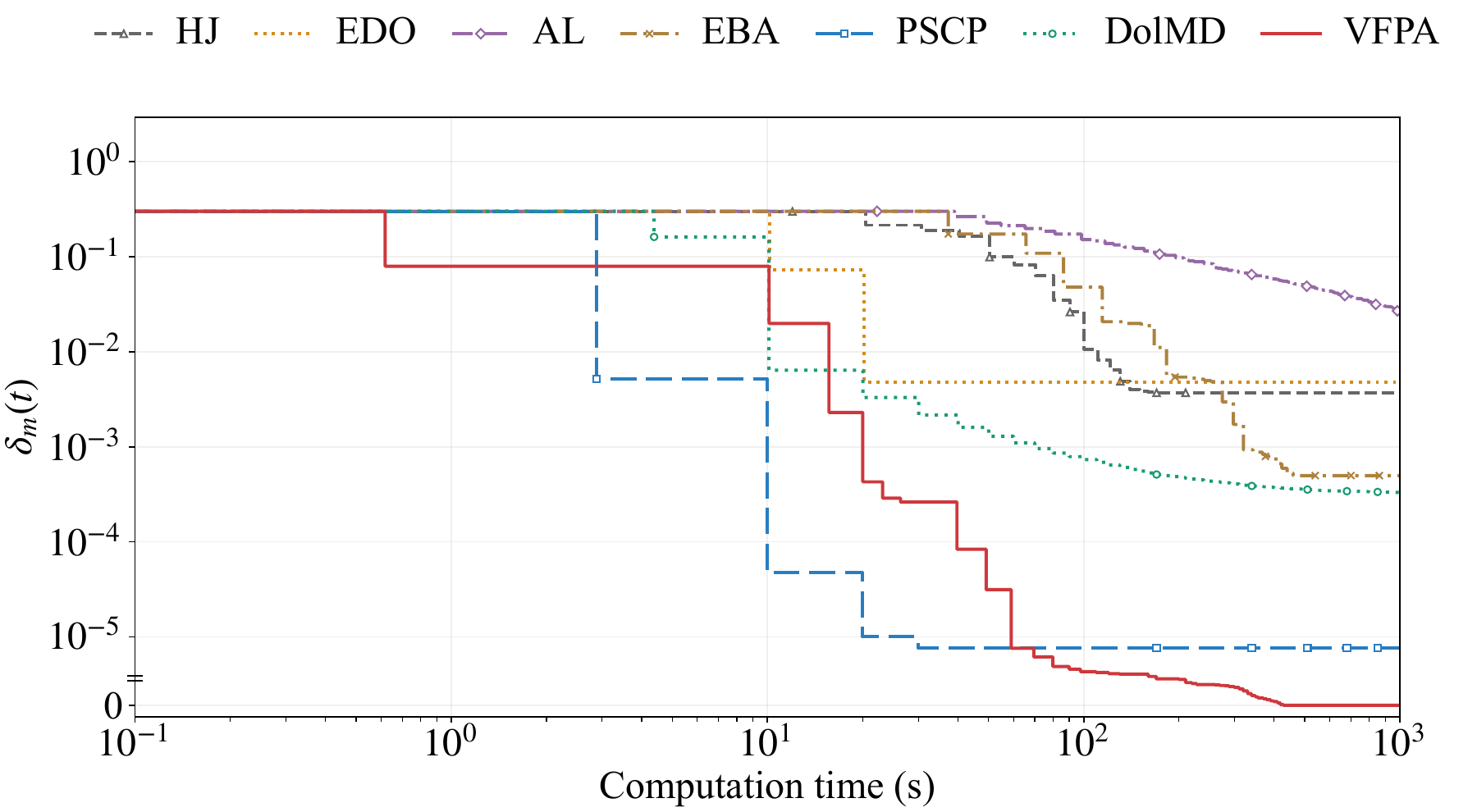}}
{Numerical comparison on Anaheim under tripled demand.
\label{fig:ahm-convergence}}
{}
\end{figure}

\begin{figure}[!ht]
\FIGURE
{\vspace{-7pt}\includegraphics[width=0.58\textwidth]{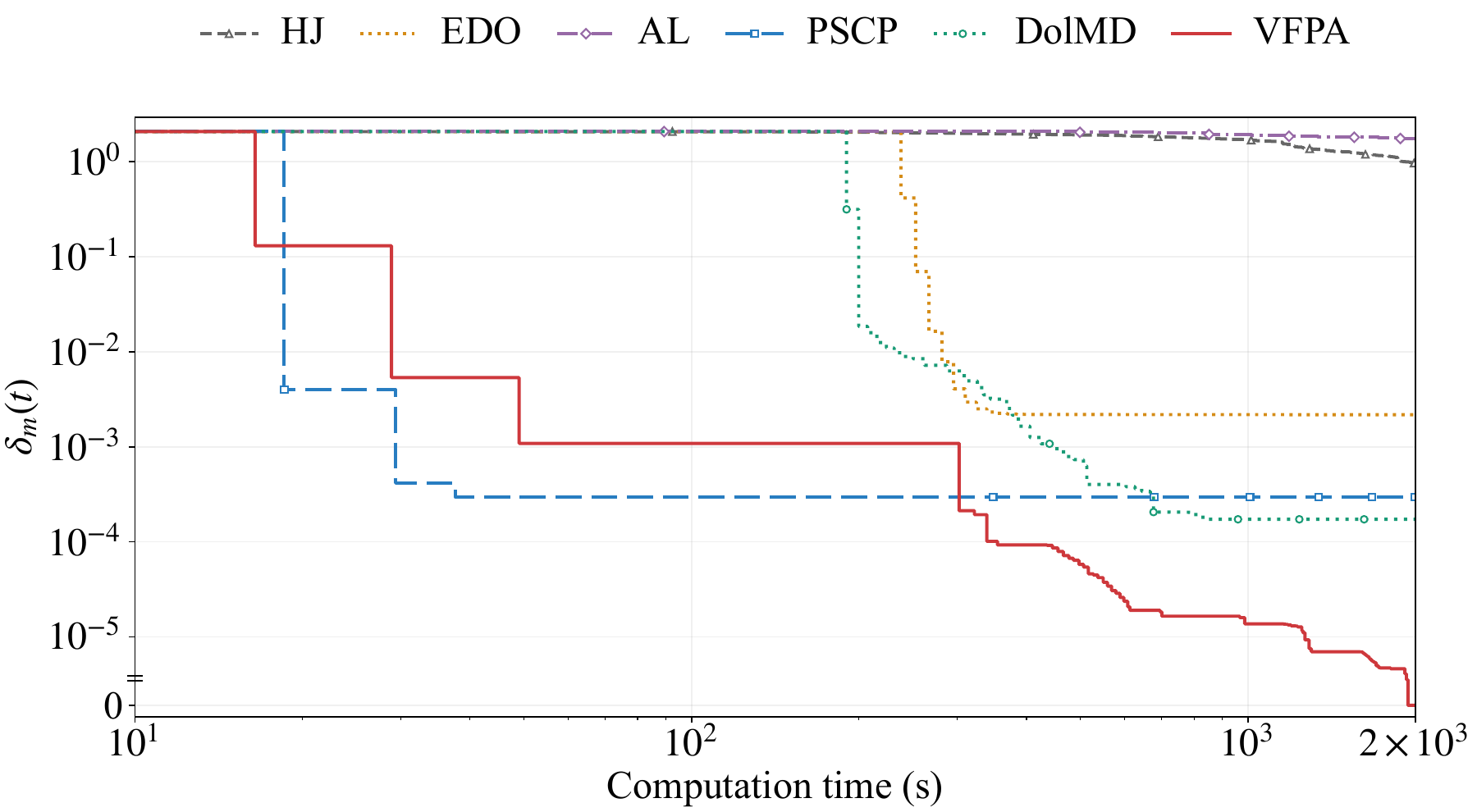}}
{Numerical comparison on Chicago--Sketch under tripled demand.
\label{fig:cs-convergence}}
{EBA is omitted because its sparse QR factorization exceeded the available memory.}
\end{figure}

To facilitate comparison across methods, we report their relative objective gaps against computation time. Specifically, for each method $m$, let $F_m(t)$ denote the lowest reevaluated total cost among its designs saved by time $t$, and let $F_{\mathrm{best}}$ be the lowest such cost attained by any method over the full time budget for the same network. For each method $m$, we define its relative objective gap at time $t$ with respect to the best observed total cost as
\vspace*{-2pt}
\begin{equation*}
\delta_m(t)
:=\frac{F_m(t)-F_{\mathrm{best}}}{F_{\mathrm{best}}}.
\end{equation*}
\vspace*{-2pt}
A zero relative objective gap means that by time $t$, method $m$ has attained the lowest reevaluated total cost observed in that comparison for the given network.
Figures~\ref{fig:ahm-convergence} and~\ref{fig:cs-convergence} plot $\delta_m(t)$ as right-continuous step curves. Each curve decreases only when a better design is saved. Both figures use a logarithmic time axis. The vertical axis for the relative objective gap is logarithmic above the compressed region near zero, with a separate tick for zero.

Figures~\ref{fig:ahm-convergence} and~\ref{fig:cs-convergence} show that VFPA achieves the lowest observed total cost within each time budget, reaching $9{,}895{,}893.31$ on Anaheim and $239{,}855{,}911.47$ on Chicago--Sketch. PSCP comes closest on Anaheim, with a final relative objective gap of $7.56\times10^{-6}$. On Chicago--Sketch, DolMD finishes closest to VFPA, with a relative objective gap of $1.73\times10^{-4}$.

The two networks show a similar pattern over time. PSCP brings the relative objective gap below $10^{-3}$ within about $10$ seconds on Anaheim and $30$ seconds on Chicago--Sketch, then makes little further progress. Its final relative objective gap on Chicago--Sketch is $2.97\times10^{-4}$. PSCP performs only a few alternating updates of capacity expansions and traffic flows for each convex subproblem, which helps reduce the computational cost per iteration. However, capacity expansions and traffic flows are closely coupled. When further reductions in the objective require simultaneous adjustments to both sets of variables, optimizing one while holding the other fixed may yield only limited improvement. This may partly explain the rapid initial progress and subsequent slowdown of PSCP. On both networks, VFPA continues to reduce the relative objective gap after PSCP has largely plateaued. VFPA optimizes directly over capacity expansions and accounts for the associated flow adjustments by solving both the UE and perturbed flow problems at each trial design during the SPG line search.

DolMD's gains come later on both networks. Each capacity update requires running the imitative logit iterations to the prescribed accuracy and differentiating through them \citep{LiEtAl2026}. This work can delay improvements early in the run.
In preliminary runs on Chicago--Sketch, we observed oscillations in DolMD's capacity updates at later iterations. To damp these oscillations, we limit the change in each link's capacity at every outer update. After the eighteenth outer update, we further reduce the step size and progressively tighten this limit.
DolMD eventually overtakes PSCP on Chicago--Sketch, while its final relative objective gap on Anaheim is $3.31\times10^{-4}$.

EDO finishes with relative objective gaps of $4.80\times10^{-3}$ on Anaheim and $2.18\times10^{-3}$ on Chicago--Sketch. It narrows each link's expansion interval using a cost derivative computed with flows held fixed. If rerouting changes the sign of that derivative, the search can discard expansions that would reduce total cost at equilibrium. HJ's final relative objective gap increases from $3.70\times10^{-3}$ on Anaheim to $0.965$ on Chicago--Sketch. HJ tests capacity changes one link at a time, so each full pass requires more trials on the network with more expandable links.

AL has the largest final relative objective gap on both networks, $2.70\times10^{-2}$ on Anaheim and $1.76$ on Chicago--Sketch. Its Frank--Wolfe iterations use shortest-path assignments to compute flow directions for the nonconvex augmented Lagrangian subproblem \citep{meng_equivalent_2001}. EBA reaches a relative objective gap of $4.98\times10^{-4}$ on Anaheim using UE link-flow sensitivities to guide capacity updates. On Chicago--Sketch, its run ended when the sparse QR factorization used to test the linear independence of new paths exhausted the available memory.

\subsection{Effect of Traffic Assignment Solver Choice on the Performance of VFPA} \label{subsec:ue-solver}

In the preceding comparisons, VFPA used ISMO \citep{DiLorenzo2015} to solve both flow problems at each trial design. Since the UE and perturbed flow problems have the same traffic assignment structure, VFPA can use other solvers with the corresponding link costs in the same capacity-update procedure. We compare ISMO with Greedy \citep{XieNieLiu2018} and iTAPAS \citep{XieXie2016}, using the Open-TNM implementations of the latter two \citep{OpenTNM2023}. Each variant uses its selected solver for both flow problems. Within each network, all three variants use the same design instance, initialization, time budget, sequence of $\rho$ values, and flow tolerances as in Section~\ref{subsec:large-networks}.

\begin{figure}[!ht]
\FIGURE
{\includegraphics[width=\textwidth]{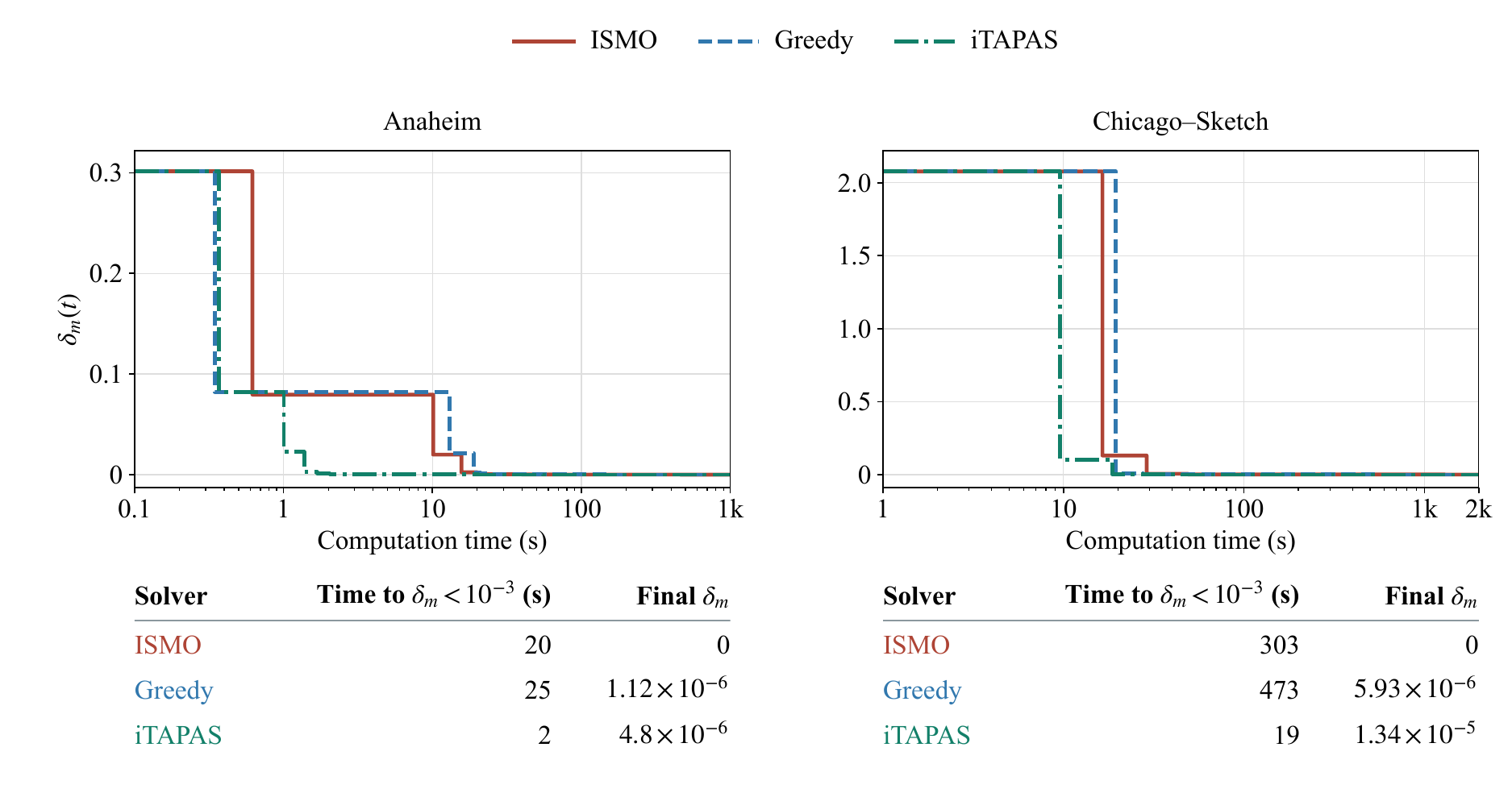}}
{Effect of traffic assignment solver choice on VFPA under tripled demand.
\label{fig:vfpa-backends}}
{The tables report the time to first reach $\delta_m(t)<10^{-3}$ and the relative objective gap at the end of each time budget.}
\end{figure}

Figure~\ref{fig:vfpa-backends} plots the relative objective gap $\delta_m(t)$ on a linear scale against computation time on a logarithmic scale. For each network, the reference is the lowest reevaluated total cost observed among the three variants. VFPA with iTAPAS is the first to reach $\delta_m(t)<10^{-3}$ on both networks, taking about $2$ seconds on Anaheim and $19$ seconds on Chicago--Sketch. On Chicago--Sketch, ISMO and Greedy reach the same threshold after about $303$ and $473$ seconds, respectively.

The curves nearly coincide late in both runs. ISMO attains the lowest total cost within each budget, and even the largest final difference from its cost is only about $0.00048\%$ on Anaheim and $0.00134\%$ on Chicago--Sketch. Thus, solver choice affects how quickly VFPA finds a low-cost design, while all three variants attain similar total costs within the available time.

\section{Conclusion}
\label{sec:Conclusion}

We developed a value function perturbation approach to the CNDP that accounts for the indirect effect of capacity expansion without differentiating either the UE link-flow mapping or the traffic assignment iterations.
We add a small multiple of the planner's objective to the Beckmann objective and use a forward difference quotient of the resulting value function to approximate the overall objective.
Once the UE link flows are available, evaluating the gradient of this approximation requires only linkwise partial derivatives and one additional traffic assignment with modified link costs at the same design.

The approximation is continuously differentiable even where the UE link-flow mapping is not.
As the perturbation parameter decreases to zero, the approximation converges uniformly and monotonically from below to the overall objective.
Under local regularity and smoothness conditions, the gradient of the approximation recovers the indirect effect of capacity expansion in the limit.
At any accumulation point of the VFPA iterates that satisfies these conditions, gradient consistency along convergent subsequences and the vanishing projected-gradient residual imply first-order stationarity for the CNDP.

In numerical comparisons with six existing methods, VFPA attained the lowest observed total cost on all three benchmark networks.
On Anaheim and Chicago--Sketch, the choice of traffic assignment solver affected how quickly VFPA found a low-cost design.
Within each time budget, the best total costs attained by the three VFPA variants differed by less than $0.0014\%$.

Future research could determine how to tighten the tolerances for the two traffic assignment problems as the perturbation decreases to ensure that the gradient error vanishes.
Another direction is to extend the approach to the joint planning of road capacity and electric vehicle charging infrastructure, where drivers choose both routes and charging locations.
A key question is whether the resulting equilibrium admits a convex formulation that still allows us to evaluate the gradient of the approximation using two traffic assignments and linkwise partial derivatives.

\section*{Author Contributions}
All authors contributed equally to this work.

\clearpage
\microtypesetup{activate=true}
\apptocmd{\AAnormalsizeXI}{\VFPASuppSkips}{}{}
\OneAndAHalfSpacedXI
\renewcommand{\TableSpaced}{\OneAndAHalfSpacedXI}
\renewcommand{\AppendixFontSize}{\normalsize}
\renewcommand{\AppendixSectionHeadSize}{\normalsize}
\setlength{\textfloatsep}{8pt plus 2pt minus 2pt}
\setlength{\intextsep}{8pt plus 2pt minus 2pt}
\setlength{\floatsep}{8pt plus 2pt minus 2pt}
\setlength{\emergencystretch}{1.5em}
\setlength{\textheight}{9in}
\setlength{\topmargin}{\dimexpr-\voffset-\headheight-\headsep\relax}
\setlength{\footskip}{28pt}
\pagestyle{supplement}
\setcounter{page}{1}
\setcounter{figure}{0}
\setcounter{table}{0}
\setcounter{algocf}{0}
\renewcommand{\theHfigure}{S\arabic{figure}}
\renewcommand{\theHtable}{S\arabic{table}}
\renewcommand{\thepage}{S\arabic{page}}
\renewcommand{\thealgocf}{S\arabic{algocf}}
\renewcommand{\thefigure}{S\arabic{figure}}
\renewcommand{\thetable}{S\arabic{table}}
\begin{center}
\textbf{Online Supplement to\\A Value Function Perturbation Approach to Continuous Network Design}\\
Junfang Tian, Shihong Sun, and Lei Guo*
\end{center}
\begin{APPENDICES}
\renewcommand{\theHsection}{appendix.\arabic{section}}

\section{Proofs and the SPG Algorithm}
\label{app:proofs}

\noindent{\bf The proof of Proposition~\ref{pro:positive-derivative}.}
Fix $\vy\in\gZ$ and $a\in\gA$. For any $\evv_a>0$, the supporting-line inequality for the convex function $\evt_a(\evy_a,\cdot)$ gives
\[
\frac{\partial\evt_a(\evy_a,\evv_a)}{\partial\evv_a}
\geq
\frac{\evt_a(\evy_a,\evv_a)-\evt_a(\evy_a,0)}{\evv_a}
>0,
\]
where the strict inequality follows from strict monotonicity.
\hfill\QED

\noindent{\bf The proof of Theorem~\ref{thm:uniform-convergence}.}
We first derive a uniform bound on the lower-level optimality gap at $\vv_\rho(\vy)$. Let
\[
\emC:=
\max_{\vy\in\gY,\,\vv\in\Omega}\emF(\vy,\vv)
-
\min_{\vy\in\gY,\,\vv\in\Omega}\emF(\vy,\vv).
\]
This constant is finite because $\emF$ is continuous and $\gY\times\Omega$ is compact.
For every $\vy\in\gY$ and $\rho>0$, the optimality of $\vv_\rho(\vy)$ in~\eqref{p:perturbed-flow-rho} implies
$\emG_\rho\bigl(\vy,\vv_\rho(\vy)\bigr) \leq\emG_\rho\bigl(\vy,\vv^{l,*}(\vy)\bigr)=\Phi(\vy).$
Using the definition of $\emG_\rho$ and dividing by $\rho$, we obtain
\begin{equation}\label{eq:uniform-gap-bound}
0\leq \evf\bigl(\vy,\vv_\rho(\vy)\bigr)-\varphi(\vy)
\leq \frac{\emF\bigl(\vy,\vv^{l,*}(\vy)\bigr)-\emF\bigl(\vy,\vv_\rho(\vy)\bigr)}{\rho}
\leq \frac{\emC}{\rho}.
\end{equation}

We next prove that $\vv_\rho$ converges uniformly to $\vv^{l,*}$ on $\gY$. The lower-level value function $\varphi$ is continuous because $\evf$ is continuous and $\Omega$ is compact.
Suppose that convergence is not uniform. Then there exist $\zeta>0$, $\rho_j\to\infty$, and $\vy^j\in\gY$
such that
$\|\vv_{\rho_j}(\vy^j)-\vv^{l,*}(\vy^j)\|\geq\zeta$.
By compactness of $\gY$ and $\Omega$, after passing to a subsequence,
$\vy^j\to\bar{\vy}$,
$\vv_{\rho_j}(\vy^j)\to\bar{\vv}$, and
$\vv^{l,*}(\vy^j)\to\widetilde{\vv}$.
It follows from the gap bound \eqref{eq:uniform-gap-bound} and continuity of $\evf$ and $\varphi$ that 
$\evf(\bar{\vy},\bar{\vv}) =\varphi(\bar{\vy}) =\evf(\bar{\vy},\widetilde{\vv}).$
Moreover, we have $\bar{\vv}\in \Omega$ and $\widetilde{\vv}\in \Omega$. Thus, the above equalities show that both $\bar{\vv}$ and $\widetilde{\vv}$ are optimal for the lower-level UE problem. Uniqueness of the UE link-flow vector gives
$\bar{\vv}=\widetilde{\vv}=\vv^{l,*}(\bar{\vy})$, contradicting the distance bound.

The nonnegativity of the lower-level optimality gap in~\eqref{appfun} and the upper bound in~\eqref{eq:monotone-lower-bound} give
\begin{equation}\label{eq:objective-error-bound}
0\leq\Phi(\vy)-\Phi_\rho(\vy)
\leq\emF\bigl(\vy,\vv^{l,*}(\vy)\bigr)
-\emF\bigl(\vy,\vv_\rho(\vy)\bigr).
\end{equation}
Since $\vv_\rho$ converges uniformly to $\vv^{l,*}$ on $\gY$ and $\emF$ is uniformly continuous on $\gY\times\Omega$, the upper bound in~\eqref{eq:objective-error-bound} converges uniformly to zero. Thus, $\Phi_\rho$ converges uniformly to $\Phi$ on $\gY$. Monotone convergence from below follows from~\eqref{eq:monotone-lower-bound}.

Finally, compactness of $\gY\times\Omega$ guarantees that $\{(\vy^k,\vv_{\rho_k}(\vy^k))\}$ has an accumulation point. Along any subsequence converging to $(\bar{\vy},\bar{\vv})$, the bound in~\eqref{eq:uniform-gap-bound} and continuity of $\evf$ and $\varphi$ imply $\evf(\bar{\vy},\bar{\vv})=\varphi(\bar{\vy})$. Uniqueness of the UE link-flow vector then gives $\bar{\vv}=\vv^{l,*}(\bar{\vy})$.
\hfill\QED

\noindent{\bf The proof of Proposition~\ref{pro:Phi}.} Recall that
\[
\Phi_\rho(\vy)
=
\min_{\vv\in\Omega}
\emG_\rho(\vy,\vv),\quad \vv_\rho(\vy)
:=
\arg\min_{\vv\in\Omega}
\emG_\rho(\vy,\vv).
\]
Then by Danskin's theorem
\citep[e.g.,][Theorem~4.13 and Remark~4.14]{BonnansShapiro2000}, the uniqueness of
$\vv_\rho(\vy)$ implies that $\Phi_\rho$ is differentiable and
$\nabla\Phi_\rho(\vy) = \nabla_1\emG_\rho \bigl(\vy,\vv_\rho(\vy)\bigr).$
It remains to show that this gradient is continuous. Since 
$\emG_\rho(\cdot,\cdot)$ is continuous, the perturbed link-flow mapping $\vv_\rho(\cdot)$ is continuous on $\gZ$ by the Berge maximum theorem. Therefore, because $\nabla_1\emG_\rho(\cdot,\cdot)$ is jointly continuous by Assumption~\ref{ass:link},  the composite mapping 
$\vy \mapsto \nabla_1\emG_\rho \bigl(\vy,\vv_\rho(\vy)\bigr)$ is continuous. That is, $\Phi_\rho$ is continuously differentiable on $\gZ$.

Finally, by the definition of $\emG_\rho$, one can easily verify that 
\[
\nabla\Phi_\rho(\vy)
=
\nabla_1\emF\bigl(\vy,\vv_\rho(\vy)\bigr)
+
\rho
\left[
\nabla_1\evf\bigl(\vy,\vv_\rho(\vy)\bigr)
-
\nabla\varphi(\vy)
\right].
\]
By Lemma~\ref{lem1}, we have
$\nabla\varphi(\vy) = \nabla_1\evf \bigl(\vy,\vv^{l,*}(\vy)\bigr),$
and therefore
\[
\nabla\Phi_\rho(\vy)
=
\nabla_1\emF\bigl(\vy,\vv_\rho(\vy)\bigr)
+
\rho
\left[
\nabla_1\evf\bigl(\vy,\vv_\rho(\vy)\bigr)
-
\nabla_1\evf
\bigl(\vy,\vv^{l,*}(\vy)\bigr)
\right].
\]
This completes the proof.
\hfill \QED

\noindent {\bf The proof of Theorem~\ref{thm:gradient-consistency}.} We first use a restricted set of paths to obtain a locally differentiable representation of the UE link-flow mapping. We then relate the Jacobian of this mapping to the derivative of the perturbed link flows with respect to $\varepsilon$ at zero.

\emph{Step 1: Restricted representation of equilibrium paths.} Let $\gE$ denote the set of equilibrated paths at $(\bar{\vy},\vv^*)$ with $\vv^*=\vv^{l,*}(\bar{\vy})$, i.e., the minimum cost paths for their respective OD pairs, and let $\gQ$ denote the remaining paths. Let $\bar{\vpi}$ be the vector of minimum OD travel costs. For each path $p\in\gR_w$, its reduced path cost is given by
$\bar r_p := \mDelta_p^\top\nabla_2\evf(\bar{\vy},\vv^*) -\bar\pi_w.$
By Assumption~\ref{ass:strict-complementarity}, there exists an
equilibrium path-flow vector $\bar{\vh}$ inducing $\vv^*$ such that
\[
\bar h_p>0,\quad \bar r_p=0,\quad p\in\gE;
\quad
\bar h_p=0,\quad \bar r_p>0,\quad p\in\gQ.
\]

Although the UE link-flow vector $\vv^*$ is unique, the equilibrium path-flow vector inducing it need not be unique. To address this issue, we adopt the restricted equilibrium construction commonly used in traffic equilibrium sensitivity analysis \citep[Section~2.1, pp.~246--247]{tobin_sensitivity_1988}. Specifically, from the columns
$\left\{ \left[\begin{smallmatrix}\mDelta_p\\ \mLambda_p\end{smallmatrix}\right] :p\in\gE \right\},$
we select a maximal linearly independent subset, denoted by $\gB$.
These paths are referred to as the working paths. Let
$\gC:=\gE\setminus\gB$ denote the remaining dependent equilibrated
paths.

By construction, the matrix
$\left[\begin{smallmatrix}\mDelta_{\gB}\\ \mLambda_{\gB}\end{smallmatrix}\right]$
has full column rank. Moreover, every column associated with $p\in\gC$ is a linear combination of the columns associated with $\gB$. 
The matrix $\mLambda_{\gB}$ has full row rank. Indeed, the stacked columns in $\gB$ span all stacked columns in $\gE$. Any row vector annihilating $\mLambda_{\gB}$ therefore annihilates $\mLambda_{\gE}$, which contains an OD-incidence column for each OD pair and has full row rank.
 
We now fix the flows on the dependent equilibrated paths
at $\bar{\vh}_{\gC}$ and allow only the working-path flows
$\vh_{\gB}$ to vary. The corresponding link-flow vector is
represented by
\begin{equation}\label{eq:restricted-v}
\vv
=
\mDelta_{\gB}\vh_{\gB}
+
\mDelta_{\gC}\bar{\vh}_{\gC},
\end{equation}
subject to the demand constraints
$\mLambda_{\gB}\vh_{\gB}
=\vd-\mLambda_{\gC}\bar{\vh}_{\gC}$.
This restricted representation removes the redundancy caused
by the possible nonuniqueness of equilibrium path flows.

\emph{Step 2: A locally differentiable representation of UE and perturbed link flows.} We consider the following restricted system with parameters
$(\vy,\varepsilon)$:
\begin{equation}\label{eq:perturb-system}
\begin{aligned}
&
\mDelta_{\gB}^{\top}
\left[
\nabla_2\evf(\vy,\vv)
+
\varepsilon\nabla_2\emF(\vy,\vv)
\right]
-
\mLambda_{\gB}^{\top}\vpi
=
\vzero,\\
&
\mLambda_{\gB}\vh_{\gB}
=
\vd-\mLambda_{\gC}\bar{\vh}_{\gC},
\end{aligned}
\end{equation}
where $\vv$ is defined by~\eqref{eq:restricted-v}. When $\varepsilon=0$, this system reduces to the restricted UE conditions. For $\varepsilon>0$, it corresponds to the first-order conditions of the perturbed flow problem
\begin{equation}\label{p:pfp}
\min_{\vv\in\Omega}
\left\{
\evf(\vy,\vv)+\varepsilon\emF(\vy,\vv)
\right\}.
\end{equation}

We first verify that the Jacobian of system~\eqref{eq:perturb-system} with respect to
$(\vh_{\gB},\vpi)$ is nonsingular at
$(\bar{\vh}_{\gB},\bar{\vpi},\bar{\vy},0)$. Let
\[
H :=
\nabla_{22}^2\evf(\bar{\vy},\vv^*)
=
\operatorname{Diag}
\left(
\frac{\partial
\evt_a(\bar{\evy}_a,\evv_a^*)}
{\partial\evv_a}
\right)_{a\in\gA}.
\]
The corresponding Jacobian is
\begin{equation}\label{eq:K}
K=\begin{bmatrix}
\mDelta_{\gB}^{\top}H\mDelta_{\gB}
&
-\mLambda_{\gB}^{\top}\\
\mLambda_{\gB}
&0
\end{bmatrix}.
\end{equation}
To prove its nonsingularity, suppose that $K\cdot(\vz^\top,\veta^\top)^\top=\vzero$. Then
\begin{equation}\label{eq:contrary}
\mDelta_{\gB}^{\top}H\mDelta_{\gB}\vz
-
\mLambda_{\gB}^{\top}\veta
=
\vzero,
\qquad
\mLambda_{\gB}\vz=\vzero.
\end{equation}
Premultiplying the first equation by $\vz^\top$ gives
$(\mDelta_{\gB}\vz)^\top H (\mDelta_{\gB}\vz) = 0.$

Since every working path is an equilibrated path, any link on a working path carries positive flow at UE under Assumption~\ref{ass:strict-complementarity}. Proposition~\ref{pro:positive-derivative} therefore implies that the corresponding diagonal entries of $H$ are strictly positive. Suppose that $\mDelta_{\gB}\vz\neq\vzero$. Then there exists a link $a$ such that $(\mDelta_{\gB}\vz)_a\neq0$. Such a link must belong to a working path, and hence $H_{aa}>0$. Since $H$ is diagonal with nonnegative entries, this implies
$(\mDelta_{\gB}\vz)^\top H(\mDelta_{\gB}\vz)>0,$
contradicting the preceding equality. Therefore, $\mDelta_{\gB}\vz=\vzero$. Together with $\mLambda_{\gB}\vz=\vzero$ and the full column rank property of the selected working paths, this implies $\vz=\vzero$. The first equation in \eqref{eq:contrary} then yields $\mLambda_{\gB}^{\top}\veta=\vzero$. Since $\mLambda_{\gB}$ has full row rank, we obtain $\veta=\vzero$. Hence the Jacobian $K$ in~\eqref{eq:K} is nonsingular.

Then by the implicit function theorem and the smoothness conditions in the theorem, there exist continuously differentiable mappings $\vh_{\gB}(\vy,\varepsilon)$ and $\vpi(\vy,\varepsilon)$ in a neighborhood of $(\bar{\vy},0)$ satisfying~\eqref{eq:perturb-system}, with
$\vh_{\gB}(\bar{\vy},0)=\bar{\vh}_{\gB}, \quad \vpi(\bar{\vy},0)=\bar{\vpi}.$
Define the local link-flow mapping by
\begin{equation}\label{eq:local-link-flow}
\vv(\vy,\varepsilon)
:=
\mDelta_{\gB}\vh_{\gB}(\vy,\varepsilon)
+
\mDelta_{\gC}\bar{\vh}_{\gC}.
\end{equation}
Since $\vv(\vy,\varepsilon)$ depends affinely on $\vh_{\gB}(\vy,\varepsilon)$, it is continuously differentiable as well and satisfies $\vv(\bar{\vy},0)=\vv^*$.

We next verify that this locally defined solution satisfies the complete optimality conditions of the perturbed flow problem \eqref{p:pfp}, rather than only the restricted system.

First, since $\bar{\vh}_{\gB}>\vzero$ and
$\vh_{\gB}(\vy,\varepsilon)$ is continuous, the
working-path flows remain strictly positive when
$(\vy,\varepsilon)$ is sufficiently close to
$(\bar{\vy},0)$. The flows on $\gC$ remain strictly
positive because they are fixed at
$\bar{\vh}_{\gC}>\vzero$.

Second, every dependent path in $\gC$ continues to
satisfy the zero-reduced-cost condition. Indeed,
the corresponding column
$(\mDelta_p^\top,\mLambda_p^\top)^\top$
is a linear combination of the working-path columns.
Therefore, its stationarity equation follows directly
from the first equation of~\eqref{eq:perturb-system}.

Finally, for every $p\in \gQ$, the reduced cost
associated with the perturbed objective is
\[
r_p(\vy,\varepsilon)
:=
\mDelta_p^\top
\left[
\nabla_2\evf\bigl(\vy,\vv(\vy,\varepsilon)\bigr)
+
\varepsilon
\nabla_2\emF\bigl(\vy,\vv(\vy,\varepsilon)\bigr)
\right]-
\mLambda_p^\top\vpi(\vy,\varepsilon).
\]
By the continuous differentiability of the local
solution mappings $\vv(\vy,\varepsilon)$ and $\vpi(\vy,\varepsilon)$, $r_p(\vy,\varepsilon)$ is continuous.
Moreover,
$r_p(\bar{\vy},0)=\bar r_p>0$.
Since $\gQ$ is finite, all these reduced costs remain
strictly positive in a sufficiently small neighborhood
of $(\bar{\vy},0)$.

Consequently, the path-flow vector consisting of $\vh_{\gB}(\vy,\varepsilon)$, $\bar{\vh}_{\gC}$, and zero flows on $\gQ$ is feasible and satisfies the complete KKT conditions of Problem~\eqref{p:pfp}. 
For $\varepsilon\geq0$, Problem~\eqref{p:pfp} is convex with a strictly convex link-flow objective, so these KKT conditions are sufficient for global optimality and the optimal link-flow vector is unique. The implicit function theorem defines a local branch for both signs of $\varepsilon$; only its nonnegative part is identified here with global minimizers.

In particular, setting $\varepsilon=0$ gives
\begin{equation}\label{eq:local-ue-identification}
\vv(\vy,0)
=
\vv^{l,*}(\vy)
\end{equation}
for all $\vy$ in a sufficiently small open neighborhood of $\bar{\vy}$ contained in $\gZ$.
Thus, $\vv^{l,*}(\vy)$ is continuously differentiable
near $\bar{\vy}$.

At $\vy=\bar{\vy}$ and $\varepsilon=1/\rho$, problems~\eqref{p:pfp} and~\eqref{p:perturbed-flow-rho} have the same unique minimizer. Hence, for all sufficiently large $\rho$,
\begin{equation}\label{eq:local-penalty-identification}
\vv_\rho(\bar{\vy})
=
\vv\left(\bar{\vy},\frac{1}{\rho}\right).
\end{equation}
The continuity of $\vv(\vy,\varepsilon)$ therefore implies
\begin{equation}\label{eq:vrho-converge-vstar}
\vv_\rho(\bar{\vy})
\longrightarrow
\vv^*
\qquad
\text{as }\rho\to\infty.
\end{equation}

\emph{Step 3: Link-flow sensitivities to capacity expansions and to the perturbation parameter.} We now differentiate the two-parameter restricted system~\eqref{eq:perturb-system} at $(\bar{\vy},0)$. Let
\[
S:=D_{\vy}\vh_{\gB}(\bar{\vy},0),
\qquad
\vs:=
\left.
\frac{\partial\vh_{\gB}(\bar{\vy},\varepsilon)}
{\partial\varepsilon}
\right|_{\varepsilon=0},
\]
where $D_{\vy}$ denotes the conventional Jacobian matrix with respect to $\vy$. By differentiating~\eqref{eq:local-link-flow} and using~\eqref{eq:local-ue-identification}, we obtain
\begin{equation}\label{eq:V=DeltaS}
D\vv^{l,*}(\bar{\vy})
=
\mDelta_{\gB}S.
\end{equation}
Similarly, define
\[
\vw
:=
\left.
\frac{\partial\vv(\bar{\vy},\varepsilon)}
{\partial\varepsilon}
\right|_{\varepsilon=0}
=
\mDelta_{\gB}\vs.
\]
Differentiating the restricted system \eqref{eq:perturb-system} with respect to $\vy$ at $(\bar{\vy},0)$ yields
\begin{equation}\label{eq:UE-sensitivity}
\mDelta_{\gB}^{\top}H\mDelta_{\gB}S
-
\mLambda_{\gB}^{\top}
D_{\vy}\vpi(\bar{\vy},0)
=
-\mDelta_{\gB}^{\top}
\nabla_{21}^2\evf(\bar{\vy},\vv^*),
\qquad
\mLambda_{\gB}S=0.
\end{equation}
This system determines the UE link-flow sensitivities with respect to capacity expansions through $D\vv^{l,*}(\bar{\vy})=\mDelta_{\gB}S$. Likewise, differentiating
system~\eqref{eq:perturb-system} with respect to
$\varepsilon$ at $(\bar{\vy},0)$ gives
\begin{equation}\label{eq:penalty-sensitivity}
\mDelta_{\gB}^{\top}H\mDelta_{\gB}\vs
-
\mLambda_{\gB}^{\top}
\left.
\frac{\partial\vpi(\bar{\vy},\varepsilon)}
{\partial\varepsilon}
\right|_{\varepsilon=0}
=
-\mDelta_{\gB}^{\top}
\nabla_2\emF(\bar{\vy},\vv^*),
\qquad
\mLambda_{\gB}\vs=0.
\end{equation}
This system determines the derivative $\vw$ of the perturbed link flows with respect to $\varepsilon$ at zero via $\vw=\mDelta_{\gB}\vs$.

We next compare these two sensitivity systems.
Premultiplying the first equation in
\eqref{eq:penalty-sensitivity} by $S^\top$
and using $\mLambda_{\gB}S=0$ and~\eqref{eq:V=DeltaS} yields
\[
S^\top\mDelta_{\gB}^{\top}
H\mDelta_{\gB}\vs=
-(\mDelta_{\gB}S)^\top
\nabla_2\emF(\bar{\vy},\vv^*)
=
-\nabla\vv^{l,*}(\bar{\vy})
\nabla_2\emF(\bar{\vy},\vv^*).
\]

On the other hand, premultiplying the first equation in~\eqref{eq:UE-sensitivity} by $\vs^\top$, using $\mLambda_{\gB}\vs=0$, and taking the transpose gives
\[
S^\top\mDelta_{\gB}^{\top}
H\mDelta_{\gB}\vs=
-\left[
\nabla_{21}^2\evf(\bar{\vy},\vv^*)
\right]^\top
\mDelta_{\gB}\vs=
-\nabla_{12}^2\evf(\bar{\vy},\vv^*)\vw,
\]
where we have used the symmetry of $H$. Comparing the preceding two identities, we obtain
\begin{equation}\label{eq:recover-sensitivity}
\nabla_{12}^2\evf(\bar{\vy},\vv^*)\vw
=
\nabla\vv^{l,*}(\bar{\vy})
\nabla_2\emF(\bar{\vy},\vv^*).
\end{equation}

This identity shows how the derivative $\vw$ of the perturbed link flows with respect to $\varepsilon$ at zero determines the indirect-effect term in $\nabla\Phi(\bar{\vy})$.

Furthermore, the continuous differentiability of $\vv(\bar{\vy},\varepsilon)$ at $\varepsilon=0$ gives
$\vv(\bar{\vy},\varepsilon) = \vv^*+\varepsilon\vw+o(\varepsilon).$
Using~\eqref{eq:local-penalty-identification} and setting $\varepsilon=1/\rho$, we obtain
\begin{equation}\label{eq:vrho-first-order}
\vv_\rho(\bar{\vy})
=
\vv^*
+
\frac{1}{\rho}\vw
+
o\left(\frac{1}{\rho}\right).
\end{equation}
Consequently,
\begin{equation}\label{eq:rho-vrho}
\rho
\left[
\vv_\rho(\bar{\vy})-\vv^*
\right]
\longrightarrow
\vw.
\end{equation}

\emph{Step 4: Gradient consistency.} By Proposition~\ref{pro:Phi},
\[
\nabla\Phi_\rho(\bar{\vy})
=
\nabla_1\emF
\bigl(\bar{\vy},\vv_\rho(\bar{\vy})\bigr)
+
\rho
\left[
\nabla_1\evf
\bigl(\bar{\vy},\vv_\rho(\bar{\vy})\bigr)
-
\nabla_1\evf(\bar{\vy},\vv^*)
\right].
\]
We examine the limits of these two terms separately. First, by~\eqref{eq:vrho-converge-vstar} and the continuity of $\nabla_1\emF$, we have
$\nabla_1\emF \bigl(\bar{\vy},\vv_\rho(\bar{\vy})\bigr) \longrightarrow \nabla_1\emF(\bar{\vy},\vv^*).$
Next, since the link travel-time functions are continuously differentiable, the mapping
$\vv\mapsto\nabla_1\evf(\bar{\vy},\vv)$
is continuously differentiable. A first-order expansion around $\vv^*$ gives
\[
\nabla_1\evf
\bigl(\bar{\vy},\vv_\rho(\bar{\vy})\bigr)
-
\nabla_1\evf(\bar{\vy},\vv^*)=
\nabla_{12}^2\evf(\bar{\vy},\vv^*)
\left[
\vv_\rho(\bar{\vy})-\vv^*
\right]
+
o\left(
\left\|\vv_\rho(\bar{\vy})-\vv^*\right\|
\right).
\]

By~\eqref{eq:vrho-first-order},
$\|\vv_\rho(\bar{\vy})-\vv^*\|=O(1/\rho)$.
Hence, after multiplying the preceding expansion
by $\rho$, the remainder term converges to zero.
Together with~\eqref{eq:rho-vrho}, this yields
\[
\rho
\left[
\nabla_1\evf
\bigl(\bar{\vy},\vv_\rho(\bar{\vy})\bigr)
-
\nabla_1\evf(\bar{\vy},\vv^*)
\right]
\longrightarrow
\nabla_{12}^2\evf(\bar{\vy},\vv^*)\vw.
\]
Applying the sensitivity identity \eqref{eq:recover-sensitivity}, we obtain
\begin{equation*}
\rho
\left[
\nabla_1\evf
\bigl(\bar{\vy},\vv_\rho(\bar{\vy})\bigr)
-
\nabla_1\evf(\bar{\vy},\vv^*)
\right]\longrightarrow
\nabla\vv^{l,*}(\bar{\vy})
\nabla_2\emF(\bar{\vy},\vv^*).
\end{equation*}

This proves~\eqref{eq:penalty-sensitivity-limit}.

Finally, combining the limits of the two terms
in $\nabla\Phi_\rho(\bar{\vy})$ gives
\[
\lim_{\rho\to\infty}
\nabla\Phi_\rho(\bar{\vy})=
\nabla_1\emF(\bar{\vy},\vv^*)
+
\nabla\vv^{l,*}(\bar{\vy})
\nabla_2\emF(\bar{\vy},\vv^*)=
\nabla\Phi(\bar{\vy}),
\]
where the last equality follows from the chain rule for $\Phi(\vy)=\emF(\vy,\vv^{l,*}(\vy))$. Thus,~\eqref{eq:gradient-consistency} holds. The proof is complete. 
\hfill\QED

\begin{algorithm}[H]
\normalsize
\DontPrintSemicolon
\SetAlgoVlined
\SetKw{KwRet}{return}
\caption{A nonmonotone SPG method for Problem~\eqref{p-penaltyapp}}
\label{alg:VFPA-SPG2}

\KwIn{$\rho>0$, $\vy^0\in\gY$, $\eta\geq0$,
$0<\alpha_{\min}<\alpha_{\max}<\infty$,
$\alpha_0\in[\alpha_{\min},\alpha_{\max}]$,
$M\in\mathbb N$ with $M\geq1$, $\gamma\in(0,1)$,
and $0<\sigma_1<\sigma_2<1$}

Set $\vg^0\gets\nabla\Phi_\rho(\vy^0)$\;

\For{$k=0,1,\ldots$}{
    \If{$\|P_{\gY}(\vy^k-\vg^k)-\vy^k\|_\infty\leq\eta$}{
        \KwRet{$\vy^k$}\;
    }

    Set $\vd^k\gets
    P_{\gY}(\vy^k-\alpha_k\vg^k)-\vy^k$
    and $\lambda\gets1$\;

    \While{$\Phi_\rho(\vy^k+\lambda\vd^k)
    >\displaystyle\max_{0\leq j\leq\min\{k,M-1\}}
    \Phi_\rho(\vy^{k-j})
    +\gamma\lambda\langle\vg^k,\vd^k\rangle$}{
        Choose $\lambda^+\in
        [\sigma_1\lambda,\sigma_2\lambda]$
        and set $\lambda\gets\lambda^+$\;
    }

    Set $\vy^{k+1}\gets\vy^k+\lambda\vd^k$ and
    $\vg^{k+1}\gets\nabla\Phi_\rho(\vy^{k+1})$\;

    Set $\vs^k\gets\vy^{k+1}-\vy^k$ and
    $\vz^k\gets\vg^{k+1}-\vg^k$\;

    \eIf{$\langle\vs^k,\vz^k\rangle\leq0$}{
        Set $\alpha_{k+1}\gets\alpha_{\max}$\;
    }{
        Set $\alpha_{k+1}\gets
        \min\!\left\{\alpha_{\max},
        \max\!\left\{\alpha_{\min},
        \frac{\langle\vs^k,\vs^k\rangle}
        {\langle\vs^k,\vz^k\rangle}\right\}\right\}$\;
    }
}
\end{algorithm}

\noindent{\bf The proof of Theorem~\ref{thm:SPG2}.}
In Algorithm~\ref{alg:VFPA-SPG2}, the objective is $C^1$ on a neighborhood of the nonempty compact convex box $\gY$. For every nonstationary iterate, the projection inequality yields
$\langle\vg^k,\vd^k\rangle\leq-\|\vd^k\|^2/\alpha_k<0.$
Continuous differentiability and the safeguarded backtracking therefore ensure finite line-search termination. With $\eta=0$, the iteration is SPG2 of \citet{birgin_nonmonotone_2000}; their convergence theorem for this algorithm gives stationarity of every accumulation point. Compactness ensures existence of accumulation points. It also implies that the continuous projected-gradient residual tends to zero: a subsequence with residual bounded away from zero would have a stationary accumulation point, a contradiction. Therefore, for any fixed $\eta>0$, the corresponding residual threshold is attained in finitely many iterations. Neither this result nor the cited theorem requires a Lipschitz gradient in the present compact setting.
\hfill\QED

\noindent{\bf The proof of Theorem~\ref{thm:main}.}
At each stage, Theorem~\ref{thm:SPG2} ensures finite termination of the SPG method because the inner tolerance is positive. The bound in~\eqref{eq:uniform-gap-bound}, derived in the proof of Theorem~\ref{thm:uniform-convergence}, gives $0\leq\Delta^r\leq\emC/\rho^r$ at every stage. If the outer iteration is continued, $\rho^r=\rho^0\tau^r\to\infty$. Hence, there exists an index $R_\epsilon$ such that $\rho^r\geq\emC/\epsilon$ and thus $\Delta^r\leq\epsilon$ for all $r\geq R_\epsilon$. Likewise, $\eta_r\to0$ gives an index $R_\eta$ such that $\eta_r\leq\eta_*$ for every $r\geq R_\eta$. Thus, both stopping tests hold no later than stage $\max\{R_\epsilon,R_\eta\}$, so the algorithm returns after finitely many outer stages, each requiring finitely many SPG iterations.

Let $r$ denote the return stage. By Proposition~\ref{pro:Phi},
\[
\vq^r=\nabla\Phi_{\rho^r}(\vy_{\rho^r})
=\nabla_1\emG_{\rho^r}(\vy_{\rho^r},\vv_{\rho^r}^u).
\]
The SPG stopping condition, together with $\eta_r\leq\eta_*$ at termination, gives the first line of~\eqref{thm:appkkt}.

The second line of~\eqref{thm:appkkt} follows from the first-order optimality condition for $\vv_{\rho^r}^u$ in~\eqref{p:perturbed-flow-rho}, since $\varphi(\vy_{\rho^r})$ is independent of the flow. The SPG and flow updates ensure that $(\vy_{\rho^r},\vv_{\rho^r}^u)\in\gY\times\Omega$. Finally, the nonnegativity of the lower-level optimality gap and the stopping test $\Delta^r\leq\epsilon$ give $0\leq\Delta^r\leq\epsilon$.
\hfill\QED

\noindent{\bf The proof of Proposition~\ref{prop:relaxed-kkt}.}
Let $\mathcal L_r$ denote the Lagrangian of~\eqref{eq:relaxed-value-formulation}. With $\delta_r$ held fixed and $\lambda^r=\rho^r$, we have
$\mathcal L_r(\vy,\vv;\rho^r) =\emG_{\rho^r}(\vy,\vv)-\rho^r\delta_r.$
Its partial gradients therefore coincide with those of $\emG_{\rho^r}$, so~\eqref{thm:appkkt} gives the relaxed problem's stationarity conditions with the same capacity residual. By $\delta_r=\Delta^r$, the value-function constraint is active at the computed pair. Feasibility, multiplier nonnegativity, and complementarity thus hold exactly. A zero capacity residual gives exact KKT conditions by the projection characterization of the normal cone.
\hfill\QED

\noindent {\bf The proof of Lemma~\ref{lem:sequential-gradient-consistency}.}
Let $\vv^*:=\vv^{l,*}(\bar{\vy})$. Since the assumptions of Theorem~\ref{thm:gradient-consistency} are satisfied, the construction in its proof yields a jointly continuously differentiable link-flow mapping $\vv(\vy,\varepsilon)$ in a neighborhood of $(\bar{\vy},0)$. After shrinking the neighborhood if necessary, there exist an open neighborhood $\mathcal V$ of $\bar{\vy}$ and a constant $\varepsilon_0>0$ such that
\begin{equation}\label{eq:twoequalities}
\vv(\vy,0)=\vv^{l,*}(\vy),
\qquad
\vv(\vy,\varepsilon)=\vv_{1/\varepsilon}(\vy)
\end{equation}
for every $\vy\in\mathcal V\cap\gY$ and $0<\varepsilon<\varepsilon_0$. These identities follow from verification of the full KKT conditions of the local restricted-path solution and uniqueness of the corresponding link-flow minimizer. In particular,
$\vv(\bar{\vy},0)=\vv^{l,*}(\bar{\vy})=\vv^*.$

Fix $\vy\in\mathcal V\cap\gY$ and
$0<\varepsilon<\varepsilon_0$.
Applying the chain rule and the fundamental theorem
of calculus componentwise to
$s\mapsto\nabla_1\evf(\vy,\vv(\vy,s))$ gives
\begin{equation}\label{eq:sequential-gradient-integral}
\begin{aligned}
\frac{
\nabla_1\evf\bigl(\vy,\vv(\vy,\varepsilon)\bigr)
-
\nabla_1\evf\bigl(\vy,\vv(\vy,0)\bigr)
}{\varepsilon}
&=
\frac{1}{\varepsilon}
\int_0^\varepsilon
\nabla_{12}^2\evf\bigl(\vy,\vv(\vy,s)\bigr)
\frac{\partial\vv}{\partial\varepsilon}
(\vy,s)\,ds
\\
&=
\int_0^1
\nabla_{12}^2\evf
\bigl(\vy,\vv(\vy,t\varepsilon)\bigr)
\frac{\partial\vv}{\partial\varepsilon}
(\vy,t\varepsilon)\,dt,
\end{aligned}
\end{equation}
where the last equality follows from the substitution
$s=t\varepsilon$. Here,
$\frac{\partial\vv}{\partial\varepsilon}(\vy,s)$
denotes the derivative with respect to the second
argument, evaluated at $(\vy,s)$.

Now consider the subsequence in the statement, for
which $\vy_{\rho^{r_j}}\to\bar{\vy}$ and
$\rho^{r_j}\to\infty$, and set
$\varepsilon_j:=1/\rho^{r_j}$.
For all sufficiently large $j$,
$\vy_{\rho^{r_j}}\in\mathcal V\cap\gY$ and
$0<\varepsilon_j<\varepsilon_0$.
Using Proposition~\ref{pro:Phi} and \eqref{eq:twoequalities}, we obtain
\begin{equation}\label{eq:sequential-gradient-expression}
\nabla\Phi_{\rho^{r_j}}(\vy_{\rho^{r_j}})
=
\nabla_1\emF\bigl(
\vy_{\rho^{r_j}},
\vv(\vy_{\rho^{r_j}},\varepsilon_j)
\bigr)
+
\frac{
\nabla_1\evf\bigl(
\vy_{\rho^{r_j}},
\vv(\vy_{\rho^{r_j}},\varepsilon_j)
\bigr)
-
\nabla_1\evf\bigl(
\vy_{\rho^{r_j}},
\vv(\vy_{\rho^{r_j}},0)
\bigr)
}{\varepsilon_j}.
\end{equation}
We examine the limits of these two terms separately.

First, since
$(\vy_{\rho^{r_j}},\varepsilon_j)\to(\bar{\vy},0)$
and $\vv$ is continuous,
$\vv(\vy_{\rho^{r_j}},\varepsilon_j) \longrightarrow \vv(\bar{\vy},0) = \vv^*.$
The joint continuity of $\nabla_1\emF$ therefore gives
\[
\nabla_1\emF\bigl(
\vy_{\rho^{r_j}},
\vv(\vy_{\rho^{r_j}},\varepsilon_j)
\bigr)
\longrightarrow
\nabla_1\emF(\bar{\vy},\vv^*).
\]

For the second term in
\eqref{eq:sequential-gradient-expression}, use
\eqref{eq:sequential-gradient-integral} with
$\vy=\vy_{\rho^{r_j}}$ and
$\varepsilon=\varepsilon_j$.
Since
\[
\sup_{t\in[0,1]}
\left(
\|\vy_{\rho^{r_j}}-\bar{\vy}\|
+
t\varepsilon_j
\right)
=
\|\vy_{\rho^{r_j}}-\bar{\vy}\|
+
\varepsilon_j
\longrightarrow0,
\]
the points $(\vy_{\rho^{r_j}},t\varepsilon_j)$
converge to $(\bar{\vy},0)$ uniformly in
$t\in[0,1]$. Consequently, continuity of $\vv$
and the identity $\vv(\bar{\vy},0)=\vv^*$ imply
\[
\sup_{t\in[0,1]}
\left\|
\vv(\vy_{\rho^{r_j}},t\varepsilon_j)-\vv^*
\right\|
\longrightarrow0.
\]
Together with the joint continuity of
$\nabla_{12}^2\evf$ and
$\partial\vv/\partial\varepsilon$, this yields
\[
\nabla_{12}^2\evf\bigl(
\vy_{\rho^{r_j}},
\vv(\vy_{\rho^{r_j}},t\varepsilon_j)
\bigr)
\frac{\partial\vv}{\partial\varepsilon}
(\vy_{\rho^{r_j}},t\varepsilon_j)
\longrightarrow
\nabla_{12}^2\evf(\bar{\vy},\vv^*)
\frac{\partial\vv}{\partial\varepsilon}
(\bar{\vy},0)
\]
uniformly for $t\in[0,1]$.
We may therefore pass to the limit under the
integral sign in
\eqref{eq:sequential-gradient-integral}.
Since the limiting integrand is independent of
$t$, the second term in
\eqref{eq:sequential-gradient-expression}
converges to
\[
\nabla_{12}^2\evf(\bar{\vy},\vv^*)
\frac{\partial\vv}{\partial\varepsilon}
(\bar{\vy},0).
\]

Combining the limits of the two terms, we obtain
\[
\nabla\Phi_{\rho^{r_j}}(\vy_{\rho^{r_j}})
\longrightarrow{}
\nabla_1\emF(\bar{\vy},\vv^*)
+
\nabla_{12}^2\evf(\bar{\vy},\vv^*)
\frac{\partial\vv}{\partial\varepsilon}
(\bar{\vy},0).
\]
The sensitivity identity established in the proof of
Theorem~\ref{thm:gradient-consistency} gives
\[
\nabla_{12}^2\evf(\bar{\vy},\vv^*)
\frac{\partial\vv}{\partial\varepsilon}
(\bar{\vy},0)
=
\nabla\vv^{l,*}(\bar{\vy})
\nabla_2\emF(\bar{\vy},\vv^*).
\]
Therefore, 
\[
\lim_{j\to\infty}
\nabla\Phi_{\rho^{r_j}}(\vy_{\rho^{r_j}})
=
\nabla_1\emF(\bar{\vy},\vv^*)
+
\nabla\vv^{l,*}(\bar{\vy})
\nabla_2\emF(\bar{\vy},\vv^*)=\nabla\Phi(\bar{\vy}),
\]
where the last equality follows by the chain rule. This proves the asserted sequential gradient consistency.
\hfill\QED

\noindent{\bf The proof of Theorem~\ref{thm:regular-stationarity}.}
Choose a subsequence with $\vy_{\rho^{r_j}}\to\bar{\vy}$. Lemma~\ref{lem:sequential-gradient-consistency} gives
$\nabla\Phi_{\rho^{r_j}}(\vy_{\rho^{r_j}})\to\nabla\Phi(\bar{\vy}).$
The inner stopping condition in Algorithm~\ref{alg:CNDP-framework} and $\eta_{r_j}\to0$ imply
\[
\left\|P_{\gY}\left(\vy_{\rho^{r_j}}-\nabla\Phi_{\rho^{r_j}}(\vy_{\rho^{r_j}})\right)-\vy_{\rho^{r_j}}\right\|_\infty
\leq\eta_{r_j}\to0.
\]
Continuity of Euclidean projection onto the closed convex set $\gY$ then gives~\eqref{eq:original-CNDP-stationarity}. Since $\rho^{r_j}\to\infty$ and $\vy_{\rho^{r_j}}\to\bar{\vy}$, Lemma~\ref{lem:sequential-gradient-consistency} applies even when the capacity iterates are only approximately stationary.
\hfill\QED

\FloatBarrier
\section{Test Networks and Results for Sioux Falls}
\label{subsec:sioux-falls}

\begin{table}[!hbp]
\normalsize
\centering
\TABLE
{Characteristics of the Test Networks
\label{tab:network-characteristics}}
{\small
\setlength{\tabcolsep}{42pt}
\renewcommand{\arraystretch}{1.10}
\begin{tabular}{@{}lccc@{}}
\hline\up
Network & \# nodes & \# links & \# OD pairs \\ \hline\up
Sioux Falls    & 24    & 76    & 552    \\
Anaheim        & 416   & 914   & 1,406  \\
Chicago--Sketch & 933   & 2,950 & 93,135 \\
\hline
\end{tabular}}
{Note. Network data are obtained from \citet{transportation_networks}.}
\end{table}

The Sioux Falls network is widely used as a test network in CNDP studies \citep{Abdulaal1979}. We follow the Sioux Falls test-instance settings of \citet{Suwansirikul1987}. Specifically, links 16, 17, 19, 20, 25, 26, 29, 39, 48, and 74 are selected for capacity expansion, and the expansion-cost coefficients are taken from that study.

Table~\ref{tab:sf_results} reports the capacity-expansion solutions, total costs, and computation times for all methods. VFPA attains the lowest total cost ($80.749$) and the shortest computation time ($1.11$ seconds) among the compared methods. PSCP yields the capacity-expansion solution closest to that of VFPA and a nearly identical total cost of $80.750$, but requires $4.61$ seconds. DolMD also obtains a comparable total cost of $80.779$ in $3.04$ seconds.
\begin{table}[!htbp]
\TABLE
{Numerical comparison on Sioux Falls. 
\label{tab:sf_results}}
{\small
\setlength{\tabcolsep}{9pt}
\renewcommand{\arraystretch}{1.10}
\begin{tabular}{@{}lccccccc@{}}
\hline\up
Variable & HJ & EDO & AL & EBA & PSCP & DolMD & VFPA \\ \hline
$y_{16}$ & 4.63 & 5.25 & 5.27 & 5.11 & 5.29 & 5.34 & 5.28 \\
$y_{17}$ & 1.34 & 1.40 & 2.34 & 2.13 & 2.08 & 2.00 & 2.07 \\
$y_{19}$ & 4.63 & 5.27 & 5.41 & 5.17 & 5.28 & 5.37 & 5.27 \\
$y_{20}$ & 1.36 & 1.37 & 2.34 & 2.11 & 2.07 & 1.98 & 2.04 \\
$y_{25}$ & 2.78 & 2.73 & 2.92 & 2.33 & 2.56 & 2.53 & 2.60 \\
$y_{26}$ & 2.78 & 2.82 & 2.93 & 2.40 & 2.58 & 2.62 & 2.60 \\
$y_{29}$ & 4.63 & 4.64 & 4.66 & 3.19 & 3.12 & 3.21 & 3.11 \\
$y_{39}$ & 4.43 & 4.37 & 4.83 & 4.61 & 4.84 & 4.75 & 4.84 \\
$y_{48}$ & 4.63 & 4.71 & 4.66 & 3.24 & 3.24 & 3.31 & 3.23 \\
$y_{74}$ & 4.43 & 4.35 & 4.83 & 4.60 & 4.88 & 4.71 & 4.89 \\
Total cost & 81.301 & 81.307 & 81.280 & 80.810 & 80.750 & 80.779 & 80.749 \\
Time (s) & 4.10 & 1.99 & 19.46 & 69.68 & 4.61 & 3.04 & 1.11\down \\ \hline
\end{tabular}}
{}
\end{table}

We next examine the iterative behavior of VFPA on the Sioux Falls instance, with an upper expansion bound of $25$ on each of the ten candidate links.
Figure~\ref{fig:sf-iteration-process}(a) plots the approximate
objective $\Phi_\rho(\vy)$ as $\rho$ increases from $1$ to $10$ and then
to $100$. Each new outer iteration starts from the capacity-expansion
vector returned by the preceding one.
By~\eqref{eq:monotone-lower-bound}, $\Phi_\rho(\vy)$ is
nondecreasing in $\rho$ for any fixed design $\vy$.
This explains the upward jumps in the approximate objective when $\rho$ increases.
Within each outer iteration, the approximate objective
generally decreases as SPG updates the design.
Figure~\ref{fig:sf-iteration-process}(b) shows a substantial
reduction in the lower-level optimality gap across the
three outer iterations. At $\rho=100$,
the approximate objective stabilizes, and the lower-level
optimality gap is approximately $7.75\times10^{-4}$
at the last plotted observation.

\begin{figure}[!htbp]
\FIGURE
{\includegraphics[width=\textwidth]{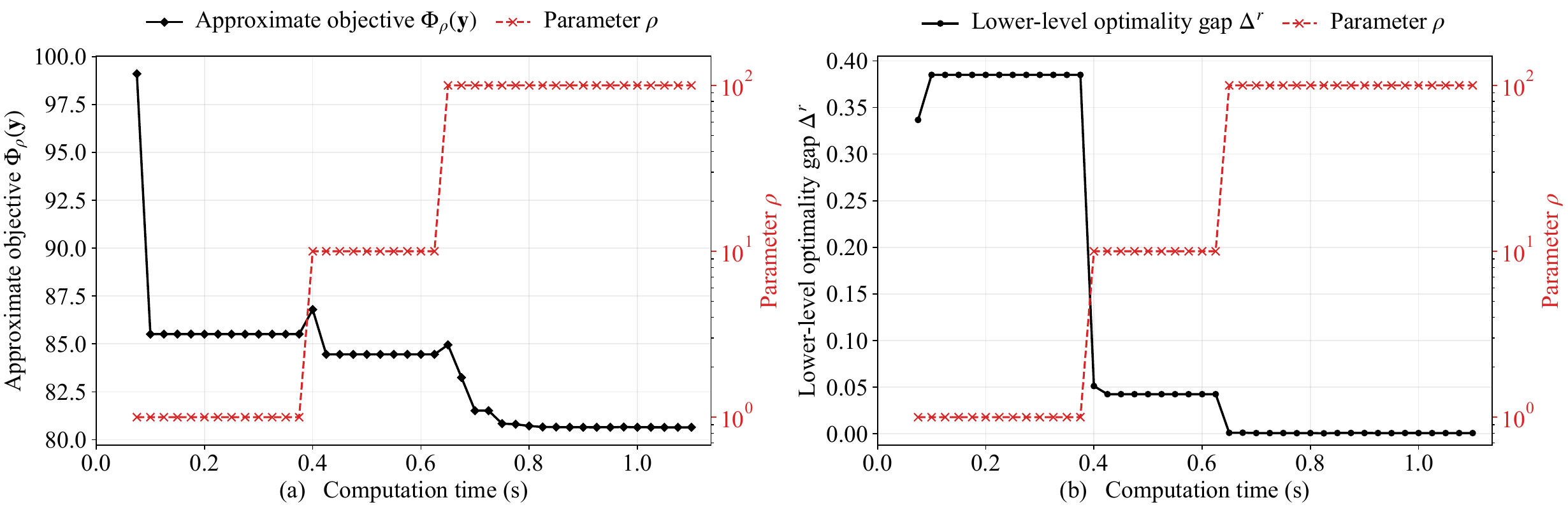}}
{Iterative behavior of VFPA on Sioux Falls.
\label{fig:sf-iteration-process}}
{\raggedright Panel (a) shows $\Phi_\rho(\vy)$ and panel (b) shows the lower-level optimality gap at each recorded design. At the end of outer iteration $r$, this gap equals $\Delta^r$.}
\end{figure}

\FloatBarrier
\setlength{\textfloatsep}{6pt plus 1pt minus 1pt}
\section{Parameter Settings}
\label{app:Parameter}

Table~\ref{tab:network-parameters} reports the core parameter settings.
The Sioux Falls settings apply to the original-demand instance,
and the Anaheim and Chicago--Sketch settings apply to the
threefold-demand experiments.
The tolerance for the UE relative gap in~\eqref{eq:ue-relative-gap} applies to both ordinary UE assignments and the common reevaluation of designs.

HJ uses an initial step size $\Delta_{\mathrm{HJ}}$ and a
step-size tolerance $\epsilon_{\mathrm{HJ}}$.
EDO uses the search-interval tolerance $\epsilon_{\mathrm{EDO}}$.
For AL, $\epsilon_{\mathrm{I}}$ and $\epsilon_{\mathrm{O}}$
are the inner and outer tolerances.
EBA uses the direction regularization parameter
$\sigma_{\mathrm{EBA}}$, and PSCP uses the gap tolerance
$\epsilon_{\mathrm{PSCP}}$.
DolMD uses an inner equilibrium accuracy baseline
$\epsilon_{\mathrm{DolMD}}$ and a design-change threshold
$\xi_{\mathrm{DolMD}}$ that also controls progressive
refinement of the inner accuracy.

On Anaheim, we replace AL's prescribed step sizes with
Armijo backtracking to ensure sufficient decrease in the
augmented Lagrangian. For EBA, we solve the UE problem
to the prescribed tolerance at each trial design to improve
the reliability of objective comparisons.

For VFPA, $\rho^0$ denotes the initial value of $\rho$. On all three networks, we divide the infinity norm of the projected-gradient residual by $\max\{1,\|\vy\|_\infty\}$ and compare the result with $\epsilon_1$.
On Sioux Falls, the inner tolerance is set to
$\epsilon_1=4.4\times10^{-4}$, and the normalized lower-level optimality gap
$\Delta^r/\varphi(\vy_{\rho^r})$ must not exceed
$\epsilon_2=2.0\times10^{-5}$.
On Sioux Falls, at $\rho=100$, the normalized projected-gradient residual and the normalized lower-level optimality gap are approximately $4.08\times10^{-4}$ and $1.67\times10^{-5}$, respectively. Both values are below their prescribed tolerances.

\begin{table}[!b]
\TABLE
{Core parameter settings by network
\label{tab:network-parameters}}
{\small
\setlength{\tabcolsep}{41pt}
\renewcommand{\arraystretch}{1.10}
\begin{tabular}{@{}lccc@{}}
\hline\up
Parameter & Sioux Falls & Anaheim & Chicago--Sketch \\ \hline
$\operatorname{R}_{\mathrm{gap}}$
 & $10^{-10}$ & $10^{-7}$ & $10^{-5}$ \\ \hline
$\Delta_{\mathrm{HJ}}$
 & $0.2$ & $1000$ & $4000$ \\
$\epsilon_{\mathrm{HJ}}$
 & $0.1$ & -- & -- \\
$\epsilon_{\mathrm{EDO}}$
 & $10^{-6}$ & -- & -- \\
$\epsilon_{\mathrm{I}}$
 & $5\times10^{-2}$ & $10^{-2}$ & $10^{-2}$ \\
$\epsilon_{\mathrm{O}}$
 & $10^{-2}$ & -- & -- \\
$\sigma_{\mathrm{EBA}}$
 & $2$ & $2$ & $2$ \\
$\epsilon_{\mathrm{PSCP}}$
 & $10^{-3}$ & -- & -- \\
$\epsilon_{\mathrm{DolMD}}$
 & $10^{-4}$ & $3\times10^{-4}$ & $10^{-4}$ \\
$\xi_{\mathrm{DolMD}}$
 & $10^{-2}$ & $5\times10^{-3}$ & $10^{-3}$ \\ \hline
$\rho^0$ (VFPA)
 & $1$ & $1$ & $40$ \\
$\epsilon_1$ (VFPA)
 & $4.4\times10^{-4}$ & $10^{-4}$ & $0.1$ \\
$\epsilon_2$ (VFPA)
 & $2.0\times10^{-5}$ & -- & -- \down\\ \hline
\end{tabular}}
{Notes. A dash indicates that the corresponding tolerance-based
stopping condition is disabled.}
\end{table}

The outer tolerance tests are disabled in the large-network budget experiments, while inner stopping conditions remain active. The successive values of $\rho$ are $1,10,100,1{,}000,10{,}000$ on Anaheim and $40,80,160$ on Chicago--Sketch. On both networks, each gradient evaluation requires solving the original and perturbed traffic assignment problems. During the first outer iteration, we set the initial relative-gap tolerance for both problems to $5\times10^{-2}$ and progressively tighten it as the SPG iterations proceed. In subsequent outer iterations, we use the fixed network-specific tolerance reported in Table~\ref{tab:network-parameters} for both problems. The three VFPA variants in Subsection~\ref{subsec:ue-solver} use the same settings within each network.

\end{APPENDICES}

\end{document}